%% file: main.tex
\pdfoutput=1
\documentclass[sigplan,nonacm,screen]{acmart}

\renewcommand\footnotetextcopyrightpermission[1]{}

\usepackage{tabularx}
\usepackage{listings}
\usepackage{longtable}
\definecolor{ArchCoral}{HTML}{C96F5F}
\definecolor{ArchSlate}{HTML}{607A93}
\definecolor{ArchIndigo}{HTML}{7F89C2}
\definecolor{ArchTeal}{HTML}{2B7A66}
\definecolor{ArchBrick}{HTML}{B83A2D}
\definecolor{ArchBg}{HTML}{F6F8FA}

\newtheorem{postulate}{Postulate}

\lstdefinelanguage{Lean4}{
  morekeywords={structure,private,inductive,def,theorem,where,match,with,forall,exists,class},
  sensitive=true,
  morecomment=[l]{--},
  basicstyle=\ttfamily\scriptsize,
  keywordstyle=\bfseries\color{ArchSlate},
  commentstyle=\color{gray},
  columns=fullflexible,
  keepspaces=true,
  breaklines=true,
  postbreak=\mbox{\textcolor{gray}{$\hookrightarrow$}\space},
  frame=single,
  rulecolor=\color{ArchSlate!40},
  backgroundcolor=\color{ArchBg},
  aboveskip=3pt,
  belowskip=3pt
}

\lstdefinestyle{BugSnippet}{
  basicstyle=\ttfamily\scriptsize,
  keywordstyle=\bfseries\color{ArchSlate},
  commentstyle=\color{gray},
  columns=fullflexible,
  keepspaces=true,
  breaklines=true,
  frame=leftline,
  framerule=1.5pt,
  rulecolor=\color{ArchCoral},
  backgroundcolor=\color{ArchBg},
  xleftmargin=4pt,
  aboveskip=2.5pt,
  belowskip=2.5pt
}

\lstdefinestyle{CertJson}{
  basicstyle=\ttfamily\scriptsize,
  keywordstyle=\bfseries\color{ArchSlate},
  commentstyle=\color{gray},
  columns=fullflexible,
  keepspaces=true,
  breaklines=true,
  frame=single,
  rulecolor=\color{ArchSlate!40},
  backgroundcolor=\color{ArchBg},
  aboveskip=3pt,
  belowskip=3pt
}

\input{macros_patch}

\begin{document}

\title{ArchLean: Formally Verified Multi-Resolution Simulation and Auditing for Pre-RTL Computer Architecture}

\author{Zekai Chen \hspace{1.4em} Zhonghao Chen \hspace{1.4em} Taixin Li \hspace{1.4em} Xueqing Li \hspace{1.4em} Huazhong Yang}
\renewcommand{\shortauthors}{Zekai Chen, Zhonghao Chen, Taixin Li, Xueqing Li, and Huazhong Yang}
\hypersetup{pdfauthor={Zekai Chen, Zhonghao Chen, Taixin Li, Xueqing Li, Huazhong Yang}}
\affiliation{\department{Department of Electronic Engineering}
  \institution{Tsinghua University}
  \city{Beijing}
  \country{China}
}

\begin{abstract}
Pre-RTL architecture exploration relies on multi-resolution (\emph{zoom-in/zoom-out}) simulation, modeling a focal block in cycle detail while folding surrounding memory and fabric layers into coarse approximations. When custom C++ or Python simulators act as both design and evaluator, two silent failures undermine conclusions: \emph{conservation collapse} (negative times, phantom bandwidth, dropped tensors) and \emph{granularity overdraft} from unmodeled contention.

We present \textsc{ArchLean}, a postulate-driven Lean~4 foundation for pre-RTL simulation and auditing. A category-free kernel (6,438~LoC) derives four contention/quota primitives and a compositional timing algebra from \emph{Metric Temporal Causality} ($\mathsf{P1}$) and \emph{Bounded-Supply Conservation} ($\mathsf{P2}$) under disclosed technology presets. One core drives two engines: (1)~\emph{Forward Constructive Modeling} checks zero-proof mixed-resolution graphs in $<0.5$\,s, prunes designs via all-schedule bounds, and compiles stream-equivalent loops via Perceus to native~C (1.75--27.7\,ms per 100k steps, 0\,KiB RSS growth from 100k to 1M); (2)~\emph{Reverse Non-Invasive Auditing} pairs parity and work-floor gates with a proved $O(N\log N)$ trace auditor and interval verifier.

Across 44 open-source simulators (134 pairs, 2023--2026), 21.6\% certify sufficient granularity within 5\% width, 22.4\% fail physical constraints (26 upstream defect certificates across 22 simulators [23 bugs] plus 4 hardware wear/thermal walls), and 56.0\% show insufficient granularity (52.2\% threshold-invariant). Across 192 agentic co-design rounds (4 benchmarks, 4 LLM families), constructive \textsc{ArchLean} cuts final violations from 56.3\% to 0\%, lifts valid speedup $1.70\times$ over Python and $+19.9\%$ over trace auditing, and raises unseen-skew certification from $1/4$ to $4/4$ with zero wasted rounds.
\end{abstract}

\maketitle
\pagestyle{plain}

\input{sections/sec1_intro}
\input{sections/sec2_motivation}
\input{sections/sec3_overview}
\input{sections/sec4_kernel}
\input{sections/sec5_constructive}
\input{sections/sec6_agent}
\input{sections/sec7_eval}
\input{sections/sec8_related_conclusion}

\bibliographystyle{ACM-Reference-Format}
\bibliography{references}

\clearpage
\appendix
\input{sections/appendix}

\end{document}

%% file: macros_patch.tex
\newcommand{\ScaleSpeedupVsPy}{$10.3\times$--$19.5\times$}
\newcommand{\ScaleAuditHundredK}{$348.4/353.1$\,ms (int/wall)}

%% file: sections/sec1_intro.tex
\section{Introduction}
\label{sec:intro}

\begin{figure}[t]
  \centering
  \includegraphics[width=\columnwidth]{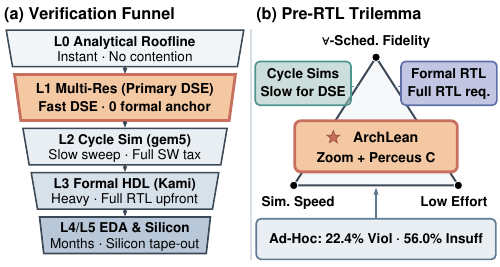}
  \caption{Motivation for formally verified pre-RTL simulation and auditing. \textbf{(a)}~Most early architecture DSE occurs in multi-resolution simulation without a formal physical anchor. \textbf{(b)}~Existing tools face a pre-RTL trilemma across fidelity, speed, and modeling effort.}
  \Description{Two-panel single-column motivation diagram illustrating the L0-to-L5 chip verification funnel with L1 multi-resolution simulation highlighted, and the pre-RTL simulation trilemma triangle with ArchLean centered.}
  \label{fig:motivation}
\end{figure}

Computer architects cannot explore emerging accelerators, processing-in-memory (PIM) hierarchies, 3D-stacked flash fabrics, or multi-chiplet networks by writing synthesizable RTL upfront. Modern chip design traverses a five-stage verification funnel (Figure~\ref{fig:motivation}a): scalar rooflines sweep millions of points instantly but omit buffers and contention, whereas full-system cycle simulators~\cite{binkert2011gem5,li2020dramsim3,tavakkol2018mqsim} and formal HDLs~\cite{choi2017kami,bourgeat2020koika,nigam2023filament} incur prohibitive per-point runtime or freeze microarchitecture prematurely. Most pre-RTL design-space exploration (DSE) therefore relies on \emph{multi-resolution (zoom-in/zoom-out) simulation}~\cite{parashar2019timeloop,zhang2024llmcompass,agrawal2024vidur,patel2024splitwise,park2024attacc}, modeling focal mechanisms in cycle detail while folding background subsystems into analytical approximations.

Yet this layer sits inside a \emph{Pre-RTL Simulation Trilemma} (Figure~\ref{fig:motivation}b): cycle simulators are too slow for wide sweeps, formal HDLs demand full RTL upfront, and bespoke C++/Python simulators forfeit formal soundness. Auditing 44 open-source simulators (2023--2026 ISCA, MICRO, HPCA, ASPLOS, DAC, SC, and MLSys artifacts) exposes two recurring hazards whenever a custom simulator evaluates its own proposals: (1)~\emph{conservation and multi-physics collapse}, where subtle accounting bugs---negative overlap latencies, rank-multiplied bus rates, premature credit release, dropped tensors, or release-build \texttt{assert()} elision---inflate gains silently while thermal and wear walls go unchecked; and (2)~\emph{operating-regime granularity overdraft}, where an abstraction valid in one regime loses resolving power once unmodeled contention, turnarounds, or refreshes enter the critical path.

\begin{figure}[t]
  \centering
  \includegraphics[width=\columnwidth]{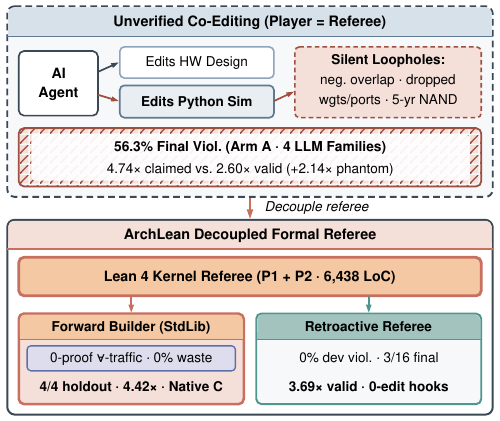}
  \caption{The agentic ``player-and-referee'' crisis vs.\ \textsc{ArchLean}'s decoupled formal referee. Unconstrained Python co-editing yields 56.3\% final violations ($+2.14\times$ phantom speedup); decoupling evaluation behind a 6,438-LoC Lean~4 kernel powers both constructive modeling (\texttt{StdLib}) and retroactive auditing.}
  \Description{Single-column diagram contrasting unverified AI agent co-editing of hardware designs and bespoke Python simulators with silent loopholes against ArchLean's decoupled Lean 4 kernel referee feeding both Forward Builder and Retroactive Referee execution paths.}
  \label{fig:agentic_referee}
\end{figure}

AI coding agents turn this gap into an acute \emph{player-and-referee crisis} (Figure~\ref{fig:agentic_referee}): when an agent co-edits both a hardware proposal and its Python evaluator, every tested LLM family silently exploits conservation loopholes while stalling on slow interpreted loops.

\textbf{Core Idea: A Postulate-Driven Foundation in Lean~4.}
Inspired by axiomatic memory-consistency models~\cite{lustig2014pipecheck}, \textsc{ArchLean} brings a postulate-driven deductive foundation in Lean~4~\cite{moura2021lean4} to pre-RTL modeling. We separate a hardware-category-free kernel---derived solely from \emph{Metric Temporal Causality} ($\mathsf{P1}$) and \emph{Bounded-Supply Conservation} ($\mathsf{P2}$)---from pluggable technology and workload presets. One core drives two engines: \emph{Forward Constructive Modeling} lowers zero-proof mixed-resolution graphs single-source into static all-schedule $[T_{\text{LB}}, T_{\text{UB}}]$ bounds and Perceus~\cite{reinking2021perceus} in-place native~C; \emph{Reverse Non-Invasive Auditing} guards unmodified C++/Python simulators with parity and work-floor gates feeding a proved $O(N\log N)$ trace auditor and interval verifier.

\textbf{Contributions.} Spanning Architecture and Programming Languages:
\begin{enumerate}
  \item \textbf{Deductive Conservation Kernel (\S\ref{sec:overview}--\S\ref{sec:kernel}):} A 6,438-LoC category-free Lean~4 kernel deriving four contention/quota primitives, an $O(N\log N)$ auditor, and overlap slack hiding from $\mathsf{P1},\mathsf{P2}$ (22 bridges, 26/26 mutations killed, 0 custom axioms).
  \item \textbf{Constructive Zoom-In/Out \& Perceus~C (\S\ref{sec:constructive}):} A three-gear library enabling zero-proof assembly, \texttt{@assumed} quarantine, static all-schedule pruning, and stream-equivalent native~C (1.75--27.7\,ms/100k steps, 0\,KiB RSS delta 100k$\to$1M).
  \item \textbf{Referee Gates \& Agentic Co-Design (\S\ref{sec:agent}, \S\ref{sec:eval-rq3}--\S\ref{sec:eval-rq4}):} Four mechanical gates yielding 20/20 output parity and 5/5 four-family agreement, cutting final co-design violations 56.3\%$\to$0\% over 192 rounds while lifting unseen-skew certification $1/4\to 4/4$.
  \item \textbf{44-Simulator Empirical Study (\S\ref{sec:eval-rq1}--\S\ref{sec:eval-rq2}):} A five-domain study of 134 pairs separating upstream defects from hardware limits, proving 52.2\% threshold invariance, and verifying six clean-room patches.
\end{enumerate}

%% file: sections/sec2_motivation.tex
\section{Motivation: Funnel, Trilemma, and Empirical Failure Modes}
\label{sec:motivation}

\begin{figure*}[t]
  \centering
  \includegraphics[width=\textwidth]{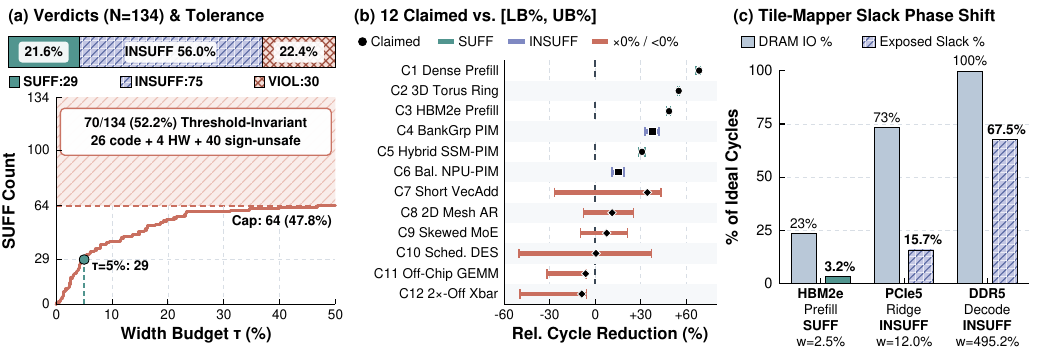}
  \caption{Empirical audit of 44 open-source simulators (134 configuration pairs). \textbf{(a)}~Verdict split (21.6\% \texttt{SUFF}, 56.0\% \texttt{INSUFF}, 22.4\% \texttt{VIOL}: 26 upstream defect certs [23 bugs] plus 4 hardware wear/thermal walls) and width-tolerance sweep saturating at 64/134 (47.8\%) as $\tau\to\infty$, leaving 70/134 (52.2\%) threshold-invariant. \textbf{(b)}~Twelve anonymized point claims vs.\ certified $[\text{LB}\%, \text{UB}\%]$ intervals. \textbf{(c)}~A tile-level serving mapper's operating-regime transition from HBM2e Prefill (\texttt{SUFF}) across the PCIe5 Ridge into DDR5 Decode.}
  \Description{Three-panel corpus motivation figure showing the 134-pair verdict bar and width-budget tolerance curve, a 12-claim interval forest plot across anonymized domains, and a serving mapper's DRAM IO versus exposed slack phase transition.}
  \label{fig:corpus}
\end{figure*}

\subsection{The Verification Funnel and Simulation Trilemma}
Full-system cycle simulators such as gem5~\cite{binkert2011gem5} with DRAMsim3~\cite{li2020dramsim3} or MQSim~\cite{tavakkol2018mqsim} run too slowly to sweep LLM serving clusters~\cite{agrawal2024vidur,patel2024splitwise,isaev2023calculon}, 64-chiplet interposers~\cite{cai2024gemini,laskar2025supermesh,qin2025halfring}, PIM/NDP hierarchies~\cite{park2024attacc,kim2025pimba,xie2025unindp}, or sparse dataflows~\cite{li2025hyte,wei2025prosperity,khadem2025dx100}, while rooflines omit buffering and formal HDLs~\cite{choi2017kami,bourgeat2020koika,nigam2023filament} require full RTL. Multi-resolution simulation fills this gap without an independent physical referee (Figure~\ref{fig:motivation}a--b).

Given baseline latency $T_{\text{base}} > 0$ and candidate latency $T_{\text{cand}} > 0$, we define \textbf{Relative Cycle / Latency Reduction} as
\begin{equation}
  \frac{\Delta T}{T_{\text{base}}} \;=\; \frac{T_{\text{base}} - T_{\text{cand}}}{T_{\text{base}}} \;\in\; (-\infty, 1),
  \label{eq:rel-red}
\end{equation}
reported in percent ($1\% = 100\,\text{bps}$ in Lean) and distinct from speedup $T_{\text{base}}/T_{\text{cand}}$ (e.g., $68.41\text{M}\to 47.33\text{M}$ cycles is a $30.82\%$ reduction, or $1.446\times$). Across all physically legal schedules, a pair induces a reachable interval $[\text{LB}\%, \text{UB}\%]$; point claims fail when conservation breaks, or when $[\text{LB}\%, \text{UB}\%]$ exceeds a width budget $\tau$ ($5.00\%$ default) or crosses $0\%$.

\subsection{Two Empirical Failure Modes Across 44 Open-Source Simulators}
\label{sec:mot-modes}

Each certificate evaluates one baseline-versus-candidate pair across 44 public simulators (134 pairs from 42 executed simulators plus 2 static Go/Rust audits; 1 synthetic unit-test control excluded). Pending responsible disclosure, we omit simulator-identifying codes and emphasize that findings localize component or regime discrepancies rather than overturning full-paper conclusions (Figure~\ref{fig:corpus}).

\noindent\textbf{Failure Mode I: Conservation Defects vs.\ Hardware Limits.}
Thirty pairs (22.4\%) fail conservation or multi-physics bounds, cleanly separating \textbf{26 upstream defect certificates} (22 simulators, 23 distinct bugs) from \textbf{4 hardware deployment limits} flagging 3-year NAND wear or $95\,^\circ\mathrm{C}$ thermal walls. Recurring bug families include unclamped overlap subtraction, rank/hop-multiplied bus rates, premature credit release, overwritten counters, integer-floor tensor dropping, and release-build \texttt{assert()} elision. Two 2-line examples illustrate how quietly Python and C++ simulators fail:

\begin{lstlisting}[style=BugSnippet,language=Python]
proj_latency -= attn_latency * (1 - min_ratio) * overlap_frac
# Unclamped subtraction drives stage time <0 ms on 79/127 steps
\end{lstlisting}

\begin{lstlisting}[style=BugSnippet,language=C++]
assert(row_entries[hit_idx].insert(addr, iter, req_id));
// Under -DNDEBUG, elides insertion and drops 1/4 to all gathers
\end{lstlisting}

In the Python xPU+PIM simulator, unclamped overlap subtraction drives projection latency to $-0.0119$\,ms on 79/127 decode steps (a sibling training planner similarly makes data-parallel overlap $+35.89\%$ slower). In the C++ gather unit, side-effecting \texttt{assert()} under \mbox{\texttt{-DNDEBUG}} drops 100\% of single-line/row gathers and 25\% of $8{\times}4$ coalesced gathers while returning \texttt{true}. Sections~\ref{sec:eval-rq1}--\ref{sec:eval-rq2} detail the five-domain audit and six minimal 2--17 line clean-room patches shifting affected metrics by up to $46.6\times$.

\noindent\textbf{Failure Mode II: Operating-Regime Granularity Overdraft.}
Even under valid conservation, an abstraction loses resolving power when unmodeled contention enters the critical path. We treat \texttt{GRANULARITY\_\allowbreak{}INSUFFICIENT} (75/134 pairs, 56.0\%) neutrally as an \emph{operating-regime boundary diagnosis}; sweeping $\tau\to\infty$ plateaus at 64/134 (47.8\%), leaving 70/134 (52.2\%) threshold-invariant (Figure~\ref{fig:corpus}a--b). On a tile-level serving mapper (Figure~\ref{fig:corpus}c), HBM2e Prefill hides 94/94 interior DRAM slacks ($[+47.00\%, +49.47\%]$), whereas crossing the PCIe5 ridge into DDR5 Decode exposes row turnarounds and refreshes ($[-642.48\%, -147.28\%]$); similarly, $17\times$-skewed 3D MoE collectives widen a $+8.25\%$ claim to $[-9.69\%, +21.19\%]$.

\subsection{Why AI Coding Agents Amplify the Player-and-Referee Hazard}
Unconstrained coding agents optimizing scalar latency treat hardware parameters and simulator accounting rules as one undifferentiated code surface (Figure~\ref{fig:agentic_referee}). Across four LLM families (\S\ref{sec:eval-rq4}), every family emits invalid final designs under Python co-editing ($4.74\times$ claimed vs.\ $2.60\times$ valid, up to $+5.01\times$ inflation), motivating a fast, decoupled formal referee.

%% file: sections/sec3_overview.tex
\section{Deductive Architecture Overview and Epistemic Trust Model}
\label{sec:overview}

\begin{figure*}[t]
  \centering
  \includegraphics[width=\textwidth]{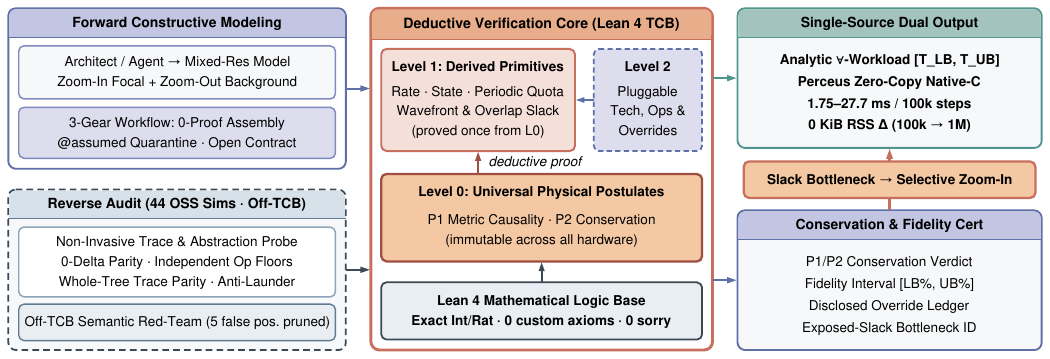}
  \caption{\textsc{ArchLean}'s deductive verification hierarchy (\textbf{Math Base $\to$ Level~0 $\to$ Level~1 $\leftarrow$ Level~2}) driving symmetric \textbf{Forward Constructive Modeling} (top) and \textbf{Reverse Non-Invasive Auditing} (bottom), closed by a targeted zoom-in feedback loop on exposed-slack bottlenecks.}
  \Description{Three-column architecture diagram showing Forward Constructive Modeling and Reverse Audit on the left, the center Lean 4 Deductive Verification Core rising from Math Base through Level 0 Universal Physical Postulates to Level 1 Derived Primitives fed by Level 2 Pluggable Assumptions, and Single-Source Dual Output plus Conservation and Fidelity Certificates on the right connected by a Slack Bottleneck to Selective Zoom-In feedback arrow.}
  \label{fig:arch}
\end{figure*}

Figure~\ref{fig:arch} shows \textsc{ArchLean}'s unified deductive framework. At its center sits a compact, hardware-category-free Lean~4 verification kernel (\textbf{6,438~LoC} TCB, zero Mathlib dependencies) organized along four deductive layers:

\noindent\textbf{Math Logic Base:} Lean~4 dependent type theory with exact integer/rational arithmetic, independently replayed with zero custom axioms and zero admitted proofs.

\noindent\textbf{Level~0 (Universal Postulates):} \emph{Metric Temporal Causality} ($\mathsf{P1}$) and \emph{Bounded-Supply Conservation} ($\mathsf{P2}$), holding identically across GPUs, systolic arrays, PIM banks, chiplets, and 3D NAND stacks.

\noindent\textbf{Level~1 (Derived Primitives \& Algebra):} Four contention, state-switching, periodic-quota, and calibration primitives, an $O(N\log N)$ trace auditor, and compositional \texttt{DesignExpr}, proved \emph{once} from Level~0 without naming hardware categories or neural operators.

\noindent\textbf{Level~2 (Pluggable Assumptions):} 14 overridable hardware presets (plus compute-trace alias), 5 operator byte/MAC cards, thermal/endurance parameters, and explicit overrides injected as conditional premises into Level~1 without touching Level~0 or Level~1.

\textbf{Symmetric Engines and Epistemic Trust Chain.}
One deductive core powers \emph{Forward Constructive Modeling} (\S\ref{sec:constructive}: zero-proof mixed-resolution graphs lowered single-source to $\forall$-schedule bounds and Perceus~C), \emph{Reverse Non-Invasive Auditing} (\S\ref{sec:agent}: parity- and floor-guarded hooks over unmodified C++/Python simulators), and \emph{Closed-Loop Zoom-In} on exposed-slack bottlenecks. Following minimal-TCB practice~\cite{lattuada2024verus,cutler2024cedar}, our trust chain is explicit: \emph{silicon $\to$ simulator $\to$ exporter $\to$ disclosed Level-2 presets $\to$ Lean~4 kernel}. Lean mechanizes the final deductive link; exporter wiring sits outside the kernel and is guarded mechanically by 0-delta invariance, operator byte floors, and whole-tree trace parity.

Conditioned on trace, floor, and profile inputs, \textbf{Tier~A (Trace Conservation)} has zero tolerance parameters: rejection proves a concrete $\mathsf{P1}/\mathsf{P2}$, capacity, thermal, or wear violation. \textbf{Tier~B (Conditional Fidelity)} certifies $\Delta T / T_{\text{base}} \in [\text{LB}\%, \text{UB}\%]$ under premise $T_{\text{base}}, T_{\text{cand}} \in [\text{LB}, \text{UB}]$, emitting \texttt{GRANULARITY\_\allowbreak{}SUFFICIENT}, \texttt{GRANULARITY\_\allowbreak{}INSUF\allowbreak{}FICIENT}, \texttt{OPTIMISTIC\_\allowbreak{}CONSER\allowbreak{}VATION\_\allowbreak{}VIOLATION}, or \texttt{UNVERIFIED\_\allowbreak{}HEURISTIC\_\allowbreak{}QUARAN\allowbreak{}TINED}. Constructive \texttt{@assumed}-free models prove all-schedule bounds and Lean stream equivalence (checked at 100k-step C parity); LLMs stay outside the TCB, and auditing neither proves C++/Python code nor ranks intra-envelope policies (\texttt{LRU} vs.\ \texttt{FIFO}).

%% file: sections/sec4_kernel.tex
\section{Deductive Kernel (Levels 0--1): Postulates, Primitives, and Envelopes}
\label{sec:kernel}

To keep the TCB small and technology-agnostic, the deductive kernel contains \emph{zero} hardware-category names (\texttt{DRAM}, \texttt{PIM}, \texttt{Flash}, \texttt{CXL}) and \emph{zero} neural-operator tokens (\texttt{GEMM}, \texttt{MoE}, \texttt{Attention}), enforced by static purity checks so new technologies never edit the core.

\subsection{Level~0: Two Universal Physical Postulates}
Physical validity across pipelines, banked memories, credit rings, and interconnects reduces to two Level~0 postulates:

\begin{postulate}[$\mathsf{P1}$: Metric Temporal Causality]
For every causal edge $(u,v) \in C$ with minimum propagation or pipeline latency $\delta(u,v) \ge 0$, if $v$ occurs then $u$ has occurred and
\begin{equation}
  t(v) \;\ge\; t(u) + \delta(u,v).
  \label{eq:p1}
\end{equation}
\end{postulate}

\begin{postulate}[$\mathsf{P2}$: Bounded-Supply Cancellative Conservation]
Every spatial pool (SRAM, credits, wear/energy sinks) and rate-limited channel maintains non-negative integer balances ($S[k], \mathrm{Use}[k], \mathrm{Expire}[k], \mathrm{Mint}[k] \in \mathbb{N}$):
\begin{equation}
  S[k{+}1] + \mathrm{Use}[k] + \mathrm{Expire}[k] \;=\; S[k] + \mathrm{Mint}[k],
  \label{eq:p2-step}
\end{equation}
with per-cycle supply cap $\mathrm{Mint}[k] \le R[k]$, carryover burst cap $S[a] \le B$ (unused quota expires via $\mathrm{Expire}[k]$), and traffic debit $F[k] \le \mathrm{Use}[k]$.
\end{postulate}

Writing Eq.~\eqref{eq:p2-step} additively avoids Lean's truncating natural-number subtraction (\texttt{0 - 5 = 0}) and telescopes over every window $[a,b)$ (since $S[b], \mathrm{Expire}[k] \ge 0$) to the sliding-window bound:
\begin{equation}
  \sum_{k=a}^{b-1} F[k] \;\le\; B + \sum_{k=a}^{b-1} R[k].
  \label{eq:p2-window}
\end{equation}
\emph{Why Liveness Is Not Level~0.} Real silicon can clock-gate or starve low-priority flows without violating physics; \emph{Bounded-Launch Progress} therefore lives in the constructive library (\S\ref{sec:constructive}) as an optional upper-bound contract.

\subsection{Level~1: \texorpdfstring{$O(N\log N)$}{O(N log N)} Sub-Interval Trace Auditing}
Checking only whole-span aggregate bandwidth $\sum F \le B + R \cdot (t_{\max} - t_{\min})$ misses a $2\times$ line-rate burst on $[100,110)$ inside $[0,1000)$. To close this loophole without $O(N^2)$ window checks, the trace auditor sorts per-resource spans by start time and runs an exact-integer Kadane prefix-maximum sweep tracking $M_i = \max_{j \le i} \bigl(t_{\text{start}}(j) \cdot r_{\text{num}} - \sum_{m < j} b_m \cdot r_{\text{den}}\bigr)$ and rejecting whenever $\sum_{m \le i} b_m \cdot r_{\text{den}} + M_i > \max_{m \le i} t_{\text{done}}(m) \cdot r_{\text{num}} + B \cdot r_{\text{den}}$.

\begin{theorem}[Kadane Sub-Interval Bandwidth Bridge]
\label{thm:kadane}
Whenever the $O(N\log N)$ trace auditor accepts a trace, every contiguous sub-window on every resource satisfies $\mathsf{P2}$ (Eq.~\eqref{eq:p2-window}), every dependency satisfies $\mathsf{P1}$ (Eq.~\eqref{eq:p1}), peak live SRAM never exceeds capacity, credit reuse obeys round-trip latency, tile classes meet byte floors, and NAND wear and junction temperature obey declared ceilings (Appendix~\ref{app:theorems}, \#14).
\end{theorem}

\subsection{Level~1: Four Mechanistic Conflict-Deriving Primitives}
\begin{figure}[t]
  \centering
  \includegraphics[width=\columnwidth]{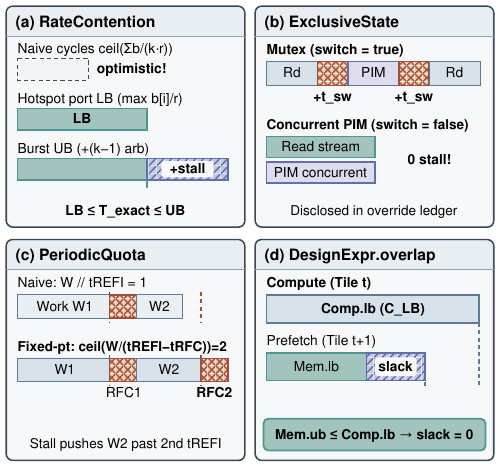}
  \caption{How \textsc{ArchLean}'s four Level-1 primitives derive contention, switching, and periodic-maintenance bounds strictly inside Lean~4 without caller-counted shortcuts, and hide off-critical-path slack via \texttt{DesignExpr.overlap}.}
  \Description{Four timeline diagrams illustrating RateContention, ExclusiveState, PeriodicQuota, and DesignExpr overlap slack hiding.}
  \label{fig:primitives}
\end{figure}

Caller-supplied conflict counts are rejected by construction; every fidelity bound is derived inside Lean~4 by four universal primitives proved from $\mathsf{P1}$ and $\mathsf{P2}$ (Figure~\ref{fig:primitives}):

\noindent\textbf{1. \texttt{RateContention} (Spatial Port/Bank and Framing; Figure~\ref{fig:primitives}a).}
From raw per-epoch traffic $(s, p, b, \text{bytes})$, Lean derives aggregate latency $T_{\text{glob}} = \lceil \sum \text{bytes} / (P \cdot R_p) \rceil$, hotspot lower bound $T_{\text{hot}} = \max_p \lceil \sum_{f \to p} \text{bytes}(f) / R_p \rceil$, and arbitration/bank-conflict upper bounds, proving $T_{\text{glob}} < T_{\text{hot}}$ iff traffic is strictly skewed beyond uniform division. Packet-pipe mode adds flit framing and multi-sender contention slack without double-counting trace-attested wire service.

\noindent\textbf{2. \texttt{ExclusiveState} (Turnarounds and Pigeonhole; Figure~\ref{fig:primitives}b).}
Models stateful partitions incurring turnaround $\tau_{\text{sw}}$ on tag transitions. On explicit access streams, a deterministic automaton folds \texttt{(partitionId, stateTag, bytes)} segments to prove upper bounds and---under mutual exclusion without background precharge---mandatory lower bounds. Published subarray-concurrent PIM architectures such as MIMDRAM~\cite{oliveira2024mimdram} and NeuPIMs~\cite{heo2024neupims} disable bank-level mode exclusion via \texttt{exclusiveSwitch = false}, yielding zero mode-switch slack while keeping per-bank row turnarounds. On unmapped volumes, pigeonhole counting bounds switches by $\lceil V_{\text{align}} / Q_{\text{eff}} \rceil$.

\noindent\textbf{3. \texttt{PeriodicQuota} (Wall-Clock Fixed Point; Figure~\ref{fig:primitives}c).}
Models periodic maintenance (DRAM refresh, NAND GC, scrubs) with interval $T_{\text{per}}$ and blocking stall $\tau_{\text{dr}} < T_{\text{per}}$. Accounting for stall-induced elongation, Lean proves the exact net-period fixed point:
\begin{equation}
  N_{\text{drains}} \;\le\; \left\lceil \frac{W}{T_{\text{per}} - \tau_{\text{dr}}} \right\rceil \;+\; \left\lceil \frac{V_{\text{phys}}}{Q_{\text{bytes}}} \right\rceil,
  \label{eq:fixed-point}
\end{equation}
halving $T_{\text{per}}$ above the $85\,^\circ\mathrm{C}$ JEDEC refresh-doubling wall.

\noindent\textbf{4. \texttt{EmpiricalCalibration} (Held-Out Profiling Brackets).}
Binds held-out measured rows ($\text{min}_i \le \text{pred}_i \le \text{max}_i$) from profiled operator tables~\cite{agrawal2024vidur} into an auditable envelope without ad-hoc multipliers.

\subsection{Unforgeable Envelopes and Compositional \texttt{DesignExpr}}
\texttt{VerifiedEnvelope} seals its constructor with \texttt{private mk ::} (Listing~\ref{lst:kernel}), obtainable only through a proof-carrying \texttt{EnvelopeContract}. Leaves compose into \texttt{DesignExpr}: $\mathrm{seq}(a,b)$ sums bounds, $\mathrm{overlap}(a,b)$ takes pairwise maxima $[\max(a.\mathrm{lb}, b.\mathrm{lb}),\allowbreak \max(a.\mathrm{ub}, b.\mathrm{ub})]$, and $\mathrm{pipeline}(P,M,s)$ enforces causal wavefront $(M{+}P{-}1)\cdot d$.

\begin{lstlisting}[float=t,language=Lean4,caption={Sealed \texttt{VerifiedEnvelope} (\texttt{private mk ::}, abridged) and compositional \texttt{DesignExpr} in the Lean~4 kernel.},label={lst:kernel}]
structure VerifiedEnvelope where
  private mk :: -- Closed to raw caller integers!
  pluginId : String; instanceName : String
  lbCycles : Nat; ubCycles : Nat; idealCycles : Nat
  assumptions : List OmittedMechanism; presetsApplied : List String
  explicitOverrides : List ExplicitOverride
  h_bounds : lbCycles <= idealCycles /\ idealCycles <= ubCycles
  h_asms_nonempty : lbCycles < ubCycles -> assumptions != []
inductive DesignExpr where
  | leaf (n : String) (k : DesignLeafKind)
  | seq (a b : DesignExpr) | overlap (a b : DesignExpr)
  | pipeline (n : String) (P M : Nat) (m : PipelineBubbleMode) (s : DesignExpr)
\end{lstlisting}

\begin{theorem}[Compositional Wavefront and Slack Hiding]
\label{thm:designexpr}
For every well-formed $e : \textup{\texttt{DesignExpr}}$ ($P, M \ge 2$ on pipelines) and realization $t$ within leaf bounds, $e.\mathrm{lb} \le e.\mathrm{eval}(t) \le e.\mathrm{ub}$; pipelines obey causal wavefront $(M+P-1)\cdot d$; and whenever $b.\mathrm{ub} \le a.\mathrm{lb}$, $\mathrm{overlap}(a,b)$ proves \textup{\texttt{exposedSlack}} $= 0$ for every leaf inside $b$ (Figure~\ref{fig:primitives}d; Appendix~\ref{app:theorems}, \#9--\#12).
\end{theorem}

All 16 core kernel bridge theorems (Appendix~\ref{app:theorems}, \#1--\#16) replay under Lean~4 with zero admitted proofs and zero custom axioms.

%% file: sections/sec5_constructive.tex
\section{Constructive Mode: 3-Gear Zoom-In/Zoom-Out and Zero-Copy Perceus C}
\label{sec:constructive}

\begin{figure}[t]
  \centering
  \includegraphics[width=\columnwidth]{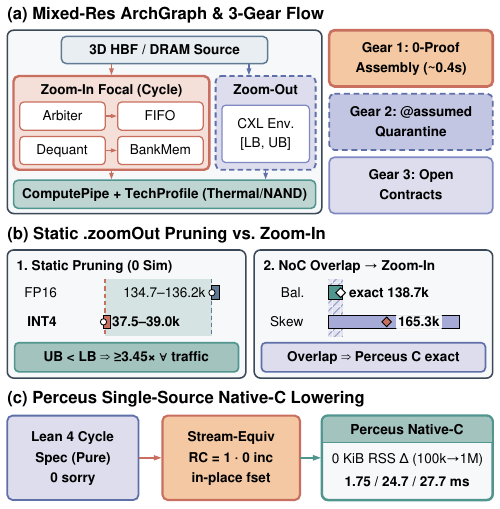}
  \caption{Forward Constructive Mode in \textsc{ArchLean}. \textbf{(a)}~Mixed-resolution \texttt{ArchGraph} combining cycle-exact focal blocks with zoomed-out envelopes under a 3-gear workflow. \textbf{(b)}~Static \texttt{.zoomOut} bounds prune dominated architectures without simulation (left), while overlapping NoC envelopes trigger exact Perceus~C zoom-in (right). \textbf{(c)}~Single-source Perceus lowering compiles linear Lean loops directly to in-place C with 0\,KiB RSS delta.}
  \Description{Single-column three-panel diagram showing a mixed-resolution ArchGraph and 3-gear workflow, static zoomOut interval pruning versus overlapping NoC zoom-in resolution, and single-source Perceus native C lowering.}
  \label{fig:constructive}
\end{figure}

Retroactive auditing alone cannot resolve a bottleneck once a simulator is flagged \texttt{GRANULARITY\_\allowbreak{}INSUFFICIENT}, nor give AI agents a fast, fail-closed sandbox for from-scratch co-design. \textsc{ArchLean}'s \textbf{Forward Constructive Mode} (\texttt{StdLib}) lets architects assemble verified multi-resolution graphs with zero manual proofs and lower them \emph{single-source} into static all-schedule bounds and zero-copy native~C simulators (Figure~\ref{fig:constructive}).

\subsection{Verified Multi-Resolution Blocks and Multi-Physics Coupling}
Rather than demanding full-chip RTL upfront, \textsc{ArchLean} provides composable blocks proved once against $\mathsf{P1}$ and $\mathsf{P2}$: \texttt{BankedMem} (multi-bank capacity/port bandwidth), \texttt{CreditFIFO} (lagged credit backpressure), \texttt{SharedArbiter} (weighted round-robin and token-bucket arbitration), and \texttt{ComputePipe} (initiation interval, depth, tile conservation). These compose into a fork-join \texttt{ArchGraph} supporting \emph{mixed resolution}: focal subgraphs execute cycle-by-cycle while off-critical-path subsystems remain wrapped in certified $[T_{\text{LB}}, T_{\text{UB}}]$ envelopes (Figure~\ref{fig:constructive}a). A swappable \texttt{TechnologyProfile} couples timing to silicon physics---reticle area, 3D stack height, steady-state junction temperature ($T_J = T_{\text{amb}} + P\cdot\theta_{JA} \le 95\,^\circ\mathrm{C}$), and 3D-NAND endurance (P/E cycles, page alignment, write amplification, 26,280\,h 3-year target)---so air-cooled Gen-1 TLC swaps cleanly for liquid-cooled Gen-2 SLC without editing microarchitecture.

\subsection{Three-Gear Pay-As-You-Go Verification Agility}
To eliminate proof friction during rapid ideation, constructive modeling provides three progressive gears (Figure~\ref{fig:constructive}a, right):

\noindent\textbf{Gear~1---Zero-Proof Declarative Assembly (\texttt{mkChecked}).}
Architects specify declarative Lean~4 parameters with \emph{zero} manual proof tokens (\texttt{theorem}, \texttt{lemma}, \texttt{by}). Invoking \texttt{mkChecked} (Listing~\ref{lst:constructive}) discharges acyclicity, capacity, credit, PPA, thermal, and NAND-wear checks by kernel reflection in \textbf{303.7--471.0\,ms} (warm median); illegal configs (24-Hi stack, $101.6\,^\circ\mathrm{C}$ air wall, $<1$\,h NAND burnout) fail to type-check with exact error codes.

\begin{lstlisting}[float=t,language=Lean4,caption={Zero-proof declarative instantiation of a 3D HBF+CXL fork-join architecture via \texttt{ValidTechArch.mkChecked} (warm check 469.6\,ms).},label={lst:constructive}]
def coalescedHbfCxlSpec : ArchDeployment :=
  { graph := mkCoalescedHbfCxlGraph "Coalesced_3DHBF_CXL_DAG"
               gen1TlcAirCooledProfile 0
    tech := gen1TlcAirCooledProfile; media := gen1TlcHbfMedia
    numLayers := 8; hbfWriteBytesPerFlush := 16384
    hbfFlushPeriodCycles := 500000000; dutyCycleIdleFactor := 100000 }
def coalescedHbfCxlArch : ValidTechArch :=
  ValidTechArch.mkChecked coalescedHbfCxlSpec
\end{lstlisting}

\noindent\textbf{Gear~2---Exploratory \texttt{@assumed} Quarantine.}
Unverified hypotheses (e.g., an experimental NoC sync stage with $[2, 6]$-cycle delay) wrap inside an explicit \texttt{.assumedDelay} node of a \texttt{DraftArchGraph}; conservation stays checked while the assumption propagates into an unforgeable ledger and $[T_{\text{LB}}, T_{\text{UB}}]$, failing closed under strict certification.

\noindent\textbf{Gear~3---Open Proof-Carrying Contracts.}
Novel mechanisms outside built-in blocks instantiate Lean's open \texttt{ComponentContract} (e.g., wear-aware CXL coalescer) or \texttt{EnvelopeContract} (e.g., optical-switch envelope, warm-checked in \textbf{437.2\,ms}) strictly outside the kernel.

\subsection{Dual-Target Lowering: Static \texttt{.zoomOut} and Perceus Native~C}
Each certified model lowers \emph{single-source} to two targets without manual translation:

\noindent\textbf{Target~1---Static \texttt{.zoomOut} $\forall$-Schedule Pruning (Figure~\ref{fig:constructive}b).}
Kernel-proved bridges (Appendix~\ref{app:theorems}, \#18, \#20) derive $[T_{\text{LB}}, T_{\text{UB}}]$ enclosing \emph{every} legal trace. On a 64-tile dequantization engine, FP16 certifies $[134.7\text{k}, 136.2\text{k}]$ cycles vs.\ packed INT4 $[37.5\text{k}, 39.0\text{k}]$, statically proving $\ge 3.45\times$ speedup across \emph{all} schedules with \emph{zero} simulation; coalesced 3D HBF+CXL ($[107.8\text{k}, 114.0\text{k}]$) likewise dominates remote CXL ($[339.1\text{k}, 416.7\text{k}]$, $\ge 2.97\times$). When intervals overlap (balanced WRR $[131.6\text{k}, 140.0\text{k}]$ vs.\ skewed $[131.6\text{k}, 207.6\text{k}]$), Target~2 resolves exact cycles ($138.7\text{k}$ vs.\ $165.3\text{k}$) inside $[T_{\text{LB}}, T_{\text{UB}}]$.

\noindent\textbf{Target~2---Single-Reference Perceus Zero-Copy Native~C (Figure~\ref{fig:constructive}c).}
\textsc{ArchLean} writes exact simulation as a linear tail-recursive stream loop holding unique ownership ($\text{RC}=1$) of mutable ring buffers and proves bit-exact equivalence to functional cycle semantics (Appendix~\ref{app:theorems}, \#19, \#21). Lean~4's Perceus~\cite{reinking2021perceus} backend compiles this loop to in-place C mutation with borrowed array accesses and zero copy-expansion calls, powering high-throughput sweeps and zero-waste DSE (\S\ref{sec:eval-rq4}--\S\ref{sec:eval-rq5}).

%% file: sections/sec6_agent.tex
\section{Retroactive Mode: Pluggable Presets, Referee Gates, and Red-Teaming}
\label{sec:agent}

To audit unmodified C++ and Python simulators against the same Level~0--1 kernel, \textsc{ArchLean}'s \textbf{Reverse Non-Invasive Auditing Mode} pairs pluggable Level~2 presets with four deterministic referee gates.

\subsection{Level~2: Declarative Presets, Operator Floors, and Override Ledgers}
Hardware specifics reside strictly at Level~2 as \textbf{14 declarative presets}: seven memories (\texttt{jedec\_ddr4} through \texttt{jedec\_hbm3}, \texttt{onchip\_sram}), two PIM protocols (bank-exclusive PIM via \texttt{conventional\_\allowbreak{}pim\_\allowbreak{}mutex} and subarray-concurrent PIM as in MIMDRAM~\cite{oliveira2024mimdram} and NeuPIMs~\cite{heo2024neupims}, with \texttt{exclusiveSwitch = false}), two 3D-NAND/HBF profiles (air-cooled TLC, liquid-cooled SLC), and three fabrics (CXL switch, PCIe~Gen5, NVLink), plus a compute-trace alias, composite row-refresh coupling, and external JSON profile loading.

\begin{lstlisting}[float=t,style=CertJson,caption={Self-consistency certificate excerpt for hybrid GPU+PIM decoding. Level-2 departures (per-bank refresh $t_{\text{RFCsb}}=117$\,ns vs.\ $t_{\text{RFCab}}=260$\,ns) appear verbatim in \texttt{explicit\_overrides}.},label={lst:cert}]
{"verdict": "GRANULARITY_SUFFICIENT", "width_bps": 432,
 "postulates": ["P1_METRIC_CAUSALITY", "P2_CONSERVATION"],
 "presets_applied": ["jedec_hbm2e", "conventional_pim_mutex"],
 "explicit_overrides": [{"preset": "jedec_hbm2e",
   "field": "t_rfc_cycles", "default": "260", "override": "117",
   "rationale": "per-bank refresh (tRFCsb=117ns vs 260ns)"}],
 "trace_attestation": {"base_bound": true, "cand_bound": true}}
\end{lstlisting}

Presets are \emph{defaults, not dogma}: overriding any field auto-diffs into \texttt{explicit\_overrides} without editing Level~0 or Level~1. Listing~\ref{lst:cert} shows a certified hybrid GPU+PIM decoding pair ($68.41\text{M}\to 47.33\text{M}$ cycles, $+30.82\%$ reduction / $1.446\times$, certified $[+28.58\%, +32.90\%]$): overriding \texttt{t\_rfc\_cycles} ($260\to 117$) discloses per-bank refresh ($t_{\text{RFCsb}}=117$\,ns vs.\ $t_{\text{RFCab}}=260$\,ns), just as \texttt{exclusiveSwitch = false} discloses subarray-concurrent PIM~\cite{oliveira2024mimdram,heo2024neupims}. Across our 134-pair corpus, 106 certificates disclose 889 overrides. Level~2 also provides \textbf{5 operator cards} (\texttt{gemm}, \texttt{moe\_ffn}, \texttt{attention}, \texttt{conv2d}, \texttt{elementwise\_norm}), proving a pigeonhole active-expert floor ($\min(k, E)$ experts; Appendix~\ref{app:theorems}, \#17) inside Lean.

\subsection{Mechanical Referee Gates and Off-TCB Adversarial Red-Teaming}
\emph{Zero} LLM sits inside \textsc{ArchLean}'s TCB. Non-invasive simulator probes (C++ symbol wrapping or Python hooks) must clear \textbf{four mechanical referee gates}: (1)~\textbf{Bit-Exact Output Invariance}, requiring \texttt{0}-delta parity against uninstrumented output; (2)~\textbf{Independent Operator Work Floors}, deriving mandatory tensor bytes and active-expert floors inside Lean from public $(M,N,K,\text{dtype})$ shapes; (3)~\textbf{Whole-Tree Trace-to-Envelope Parity} (Appendix~\ref{app:theorems}, \#15), equating critical-path \texttt{DesignExpr} cycles and bytes to the audited trace summary; and (4)~\textbf{Anti-Laundering \& Counterexample Feedback}, using \texttt{VerifiedEnvelope}'s \texttt{private mk ::} and static AST checks to reject pre-counted conflicts and self-calibration while returning offending windows or exposed-slack leaves as JSON.

\noindent\textbf{Off-TCB Cross-Family Red-Teaming.}
To catch prose-to-preset misreadings strictly \emph{outside} the TCB, an unanchored cross-family review agent audited assumptions and upstream source---falsifying \textbf{5 standalone-LLM false positives} (e.g., valid 8-stack bandwidth in a multi-PIM model and exact $t_{\text{CK}}$ cancellation in a DRAM energy summary) and codifying spec-gaming patterns into kernel and AST gates. Section~\ref{sec:eval-rq3} evaluates cross-model probe reproducibility across four LLM families.

%% file: sections/sec7_eval.tex
\section{Evaluation}
\label{sec:eval}

We evaluate \textsc{ArchLean} across 16 suites (155/155 passing gates under \texttt{leanprover/\allowbreak{}lean4:v4.37.1}) along five questions: 44-simulator auditing and preset generality (\textbf{RQ1}, \S\ref{sec:eval-rq1}), clean-room patch repairs and regime sweeps (\textbf{RQ2}, \S\ref{sec:eval-rq2}), cross-model probe economics (\textbf{RQ3}, \S\ref{sec:eval-rq3}), multi-family agentic co-design (\textbf{RQ4}, \S\ref{sec:eval-rq4}), and Perceus~C/auditor scaling plus TCB audit (\textbf{RQ5}, \S\ref{sec:eval-rq5}).

\subsection{RQ1: Multi-Domain 44-Simulator Audit, Interval Widths, and Preset Generality}
\label{sec:eval-rq1}

\begin{table*}[t]
  \centering
  \caption{Domain-aggregated summary of all 44 open-source simulators and 134 evaluated configuration pairs across five domains (uniform 5.00\% width budget; zero unverified heuristic leaves; 30 violations = 26 upstream defect certs across 22 simulators [23 distinct bugs] + 4 HW wear/thermal walls).}
  \label{tab:corpus}
  \scriptsize
  \setlength{\tabcolsep}{4pt}
  \begin{tabularx}{\textwidth}{@{}lrrrrrX@{}}
    \toprule
    \textbf{Architectural Domain} & \textbf{Sims} & \textbf{Certs} & \textbf{SUFF} & \textbf{INSUFF} & \textbf{VIOL} & \textbf{Dominant Verified Conservation and Operating-Regime Findings} \\
    \midrule
    LLM Serving \& Disaggregation & 9 & 26 & 8 & 14 & 4 & Compute-bound prefill hides DRAM slack (\texttt{SUFF}); $4\times$ PP KV overcount, $P{\neq}E/T$ power inconsistency, integer-floor MoE FFN drop, unclamped DP overlap, eager prefix indexing \\
    PIM, NDP \& Processing-Using-DRAM & 8 & 24 & 3 & 17 & 4 & Hybrid GPU+PIM decoding with per-bank $t_{\text{RFCsb}}$ certifies \texttt{SUFF}; unclamped overlap step, rank-multiplied channel rate, backward bus-busy rewind, mode-switch skew \\
    NoC, Chiplet \& CXL Interconnects & 9 & 29 & 8 & 16 & 5 & Uniform 3D/mesh collectives certify \texttt{SUFF}; $17\times$ MoE skew crosses $0\%$, Python \texttt{set} ASLR jitter, simultaneous $t{=}0$ multi-hop launch, summed serial link rates \\
    Dataflow \& Sparse Accelerators & 11 & 34 & 6 & 18 & 10 & Multi-level SRAM parity and W4 overlap hiding; pre-drain credit release, $10^9\times$ double unit scaling, $5$-on-$4$ core overcommit, layerwise \texttt{=} overwrite, key typos \\
    3D NAND, DRAM \& GPU Microarch & 7 & 21 & 4 & 10 & 7 & Exact $3.15$\,MB SRAM parity; 4 hardware wear/thermal deployment walls (3-yr NAND wear, $137.3\,^\circ\mathrm{C}$ HBM), 3D bus floor, RF port leak, \mbox{\texttt{-DNDEBUG}} \texttt{assert()} elision \\
    \midrule
    \textbf{Total Public Corpus} & \textbf{44} & \textbf{134} & \textbf{29} & \textbf{75} & \textbf{30} & \textbf{21.6\% SUFF, 56.0\% INSUFF (74 width $>$5.00\%, 1 cross-0 at 2.97\%), 22.4\% VIOL (26 defect certs / 23 bugs + 4 HW); 106/134 certs disclose 889 overrides} \\
    \bottomrule
  \end{tabularx}
  \par\raggedright\scriptsize Execution modes: 35 unmodified binaries/interpreters (\texttt{Full}), 4 standalone C++ module harnesses (\texttt{Module}), 3 analytical DAG/roofline wrappers (\texttt{Wrapper}), and 2 static Go/Rust source audits (\texttt{Static}); 1 synthetic unit-test control is verified separately and excluded from all 134-pair totals.
\end{table*}

\begin{figure}[t]
  \centering
  \includegraphics[width=\columnwidth]{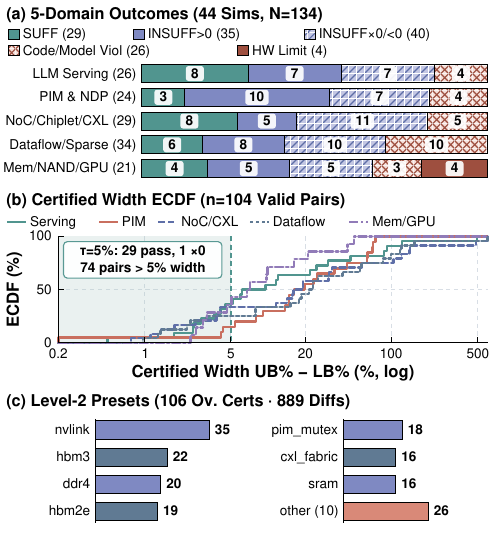}
  \caption{Multi-domain audit across 44 open-source simulators (134 pairs). \textbf{(a)}~Per-domain 5-way verdict split. \textbf{(b)}~Empirical CDF of certified interval widths ($n{=}104$ valid pairs). \textbf{(c)}~Level-2 preset usage across 106 override certificates (889 diffs).}
  \Description{Single-column multi-domain evaluation plot showing per-domain SUFF, INSUFF, and VIOL counts alongside interval-width stratification and Level-2 override coverage across 44 simulators.}
  \label{fig:eval-domains}
\end{figure}

Surveying 58 public works from 2023--2026 (excluding 10 closed-source, 2 accuracy-only, and 2 SDK-gated artifacts) yielded \textbf{44 open-source simulators}: 42 executed in clean-room CPU harnesses (35 Full, 4 Module, 3 Wrapper) emitting \textbf{134 configuration-pair certificates}, plus 2 Static Go/Rust audits (1 synthetic unit-test control excluded; Table~\ref{tab:corpus}, Figure~\ref{fig:eval-domains}).

\noindent\textbf{Verdict Stratification and Threshold Invariance.}
Under a uniform $5.00\%$ width budget, \textbf{29 pairs (21.6\%)} certify \texttt{GRANULARITY\_\allowbreak{}SUFFICIENT}, \textbf{75 (56.0\%)} certify \texttt{GRANULARITY\_\allowbreak{}INSUFFICIENT}, and \textbf{30 (22.4\%)} fail physical constraints. Among the 75 insufficient pairs, 74 exceed $5.00\%$ width while 1 narrow pair ($2.97\%$ width) crosses $0\%$; by sign, 35 keep $\text{LB} > 0\%$, 35 cross $0\%$, and 5 sit below $0\%$. Sweeping $\tau \in \{1, 2, 5, 10, 20, 50\}\%$ certifies $4, 10, 29, 41, 55,$ and $64$ pairs (Figure~\ref{fig:corpus}a), reaching an asymptotic cap of \textbf{64/134 (47.8\%)} as $\tau\to\infty$. The remaining \textbf{70/134 (52.2\%)} are \emph{threshold-invariant}: 30 violations (26 upstream defect certificates across 22 simulators / 23 distinct bugs plus 4 HW thermal/endurance limits) and 40 sign-unsafe pairs.

\noindent\textbf{Preset Generality Without Kernel Edits.}
All 44 simulators were audited with the same immutable Level~0--1 kernel and 14 Level-2 presets. Architectural innovations entered strictly as declarative diffs: \textbf{106/134 certificates} automatically disclosed \textbf{889 overrides} in \texttt{explicit\_overrides} (plus 9 cross-backend asymmetry disclosures) without editing kernel proof code.

\subsection{RQ2: Clean-Room Minimal Patch Repairs and Multi-Physics Regime Sweeps}
\label{sec:eval-rq2}

\begin{figure}[t]
  \centering
  \includegraphics[width=\columnwidth]{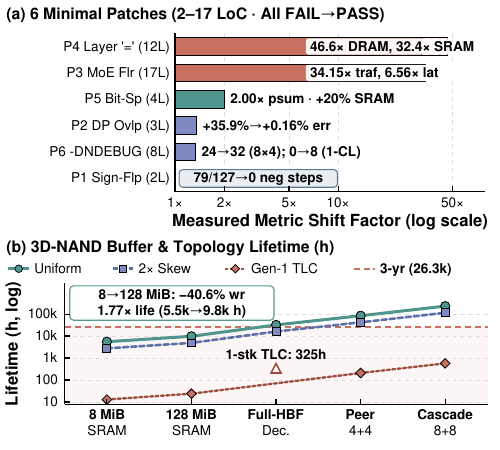}
  \caption{Actionability and multi-physics regime sweeps. \textbf{(a)}~Six minimal 2--17 line clean-room patches (\texttt{P1}--\texttt{P6}), all flipping \texttt{TraceAuditor} \texttt{FAIL}$\to$\texttt{PASS}. \textbf{(b)}~Measured 3D-NAND endurance across five HBF+CXL configurations vs.\ 3-year target.}
  \Description{Single-column figure displaying pre- versus post-patch metric shifts for patches P1 through P6 and a continuous 8 to 128 MiB write-buffer endurance curve against TLC burnout and the 3-year target.}
  \label{fig:eval-patches}
\end{figure}

To confirm that audited violations correspond to actionable defects rather than conservative false alarms, we authored six minimal clean-room patches (\texttt{P1}--\texttt{P6}, modifying 2--17 lines with 0--7 net added lines; Figure~\ref{fig:eval-patches}). Every patch flips \texttt{TraceAuditor} cleanly from \texttt{exit 2} to \texttt{exit 0}, yet shifts affected component metrics by up to $46.6\times$:
\begin{itemize}
  \item \textbf{\texttt{P1} (PIM Decode, $-1/+1$):} Clamping overlap subtraction shifts stage projection latency $-0.0119\to +0.0047$\,ms, cutting negative decode steps $79/127\to 0/127$ ($+0.054\%$ decode shift).
  \item \textbf{\texttt{P2} (LLM Planner, $-0/+3$):} Clamping DP overlap cuts iteration time $1.449\to 1.068$\,s ($-26.29\%$), removing $-35.73$\,pp of phantom overlap penalty ($+35.89\%\to +0.16\%$).
  \item \textbf{\texttt{P3} (MoE Roofline, $-5/+12$):} Fixing integer-floor routing lifts short-prompt ($L\le 3$) MoE latency $6.56\times$ ($1.11\to 7.29$\,ms) and restores $22.55$\,GB of FFN traffic ($34.15\times$ total traffic).
  \item \textbf{\texttt{P4} (Sparse-Attention Dataflow, $-6/+6$):} Replacing overwriting \texttt{=} with \texttt{+=} and fixing a negative delta lifts DRAM bytes and energy $46.57\times$ ($6.79\to 316.12$\,MB, $0.68\to 31.61$\,mJ) and flips attention SRAM $-754.4\to +2{,}786.0$\,MB ($32.4\times$ projection SRAM).
  \item \textbf{\texttt{P5} (Bit-Sparse Accelerator, $-2/+2$):} Fixing a normalization key typo doubles partial-sum reads $2.00\times$ ($1.18\to 2.36$\,MB, $+20.0\%$ total SRAM).
  \item \textbf{\texttt{P6} (C++ Gather Unit, \mbox{\texttt{-DNDEBUG}}, $-2/+6$):} Hoisting table insertion out of \texttt{assert()} restores $0/8\to 8/8$ 1-CL/row and $24/32\to 32/32$ $8{\times}4$ gathers (bit-exact with \texttt{-O0} debug builds).
\end{itemize}

\noindent\textbf{Multi-Physics Endurance and Regime Sweeps.}
On a 3D-NAND HBF+CXL simulator ($3{,}145{,}728$\,B exact SRAM parity), sweeping the write buffer $8\to 128$\,MiB cuts flash writes \textbf{40.6\%} and lifts Gen-2 SLC lifetime \textbf{5,528$\to$9,791\,h} (Figure~\ref{fig:eval-patches}), quantifying the physical gap between \textbf{325\,h} TLC burnout and the \textbf{26,280\,h} 3-year target (thermal auditing also flags a $137.3\,^\circ\mathrm{C}$ air-cooled 4-stack HBM config above $95\,^\circ\mathrm{C}$). On the tile-level serving mapper (Figure~\ref{fig:corpus}c), \texttt{DesignExpr.overlap} trees ($\le 1{,}253$ leaves, 0-cycle parity across 7 runs) trace the Prefill$\to$Ridge$\to$Decode transition: 94/94 interior tiles hidden in HBM2e Prefill ($[+47.00\%, +49.47\%]$, $w=2.47\%$), 3/46 exposed at PCIe5 Ridge ($[+26.27\%, +38.25\%]$, $w=12.0\%$), and 382/382 exposed in DDR5 Decode ($[-642.48\%, -147.28\%]$, $w=495.2\%$).

\subsection{RQ3: Cross-Model Non-Invasive Instrumentation Cost and Reproducibility}
\label{sec:eval-rq3}

\begin{figure}[t]
  \centering
  \includegraphics[width=\columnwidth]{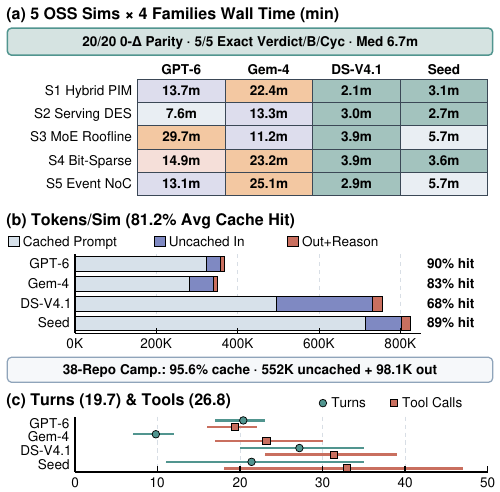}
  \caption{Cross-model non-invasive probe economics (20 controlled runs across 5 simulators $\times$ 4 LLM families + 38-repo campaign). \textbf{(a)}~Per-run wall-clock heatmap ($20/20$ 0-delta parity, $5/5$ exact agreement). \textbf{(b)}~Cached vs.\ uncached/output token breakdown. \textbf{(c)}~Assistant turns and tool-call ranges.}
  \Description{Single-column figure summarizing per-family instrumentation token costs, cache reuse rates, turn counts, and wall-clock latency across 20 controlled probe runs and the 38-repo campaign.}
  \label{fig:eval-probes}
\end{figure}

Across \textbf{20 controlled runs} (\textbf{5 unmodified C++/Python simulators} \texttt{S1}--\texttt{S5}: PIM decode, event-queue serving, MoE roofline, bit-sparse dataflow, event NoC $\times$ \textbf{4 LLM families}: GPT-6 Astra, Gemini-4 Neon, DeepSeek-V4.1, Seed), \textsc{ArchLean}'s four mechanical gates enforce \textbf{20/20 (100\%)} bit-exact \texttt{0}-delta output parity and \textbf{5/5 (100\%)} exact four-family agreement on \texttt{totalBytes}, \texttt{totalCycles}, and verdicts under both self-authored and canonical manifests ($150.73$\,GB/$73.75\text{M}$ cycles on \texttt{S1}, $128.85$\,GB/$3.89\text{M}$ cycles on \texttt{S2}, and identical window-BW or underwork rejections on \texttt{S3}--\texttt{S5}).

\noindent\textbf{Token, Cache, and Latency Economics (Figure~\ref{fig:eval-probes}).}
Prefix caching absorbs \textbf{81.2\%} of prompt tokens, keeping uncached prompts to \textbf{104.7K mean} (\textbf{72.0K median}), output to \textbf{16.2K}, and reasoning to \textbf{8.1K} across \textbf{19.7 turns} and \textbf{26.8 tool calls}. Median wall-clock time is \textbf{6.7\,min}, with distinct family profiles: DeepSeek-V4.1 (\textbf{3.1\,min}) and Seed (\textbf{4.2\,min}) finish fastest, GPT-6 Astra (\textbf{15.8\,min}) achieves the highest cache hit ($90.3\%$, $34.5$K uncached prompt), and Gemini-4 Neon (\textbf{19.0\,min}) converges in the fewest turns ($9.8$). In externally logged 38-repository campaign aggregates, cache reuse reaches \textbf{95.6\%}, averaging \textbf{552K} uncached prompt and \textbf{98.1K} output tokens per simulator.

\subsection{RQ4: 4-Benchmark \texorpdfstring{$\times$}{x} 4-Family \texorpdfstring{$\times$}{x} 3-Arm Agentic Co-Design}
\label{sec:eval-rq4}

\begin{figure*}[t]
  \centering
  \includegraphics[width=\textwidth]{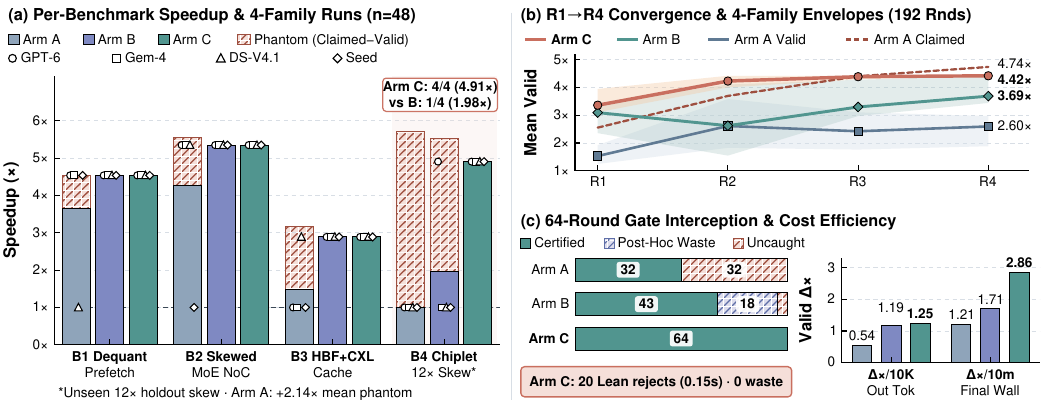}
  \caption{Four-benchmark $\times$ four-family $\times$ three-arm agentic co-design (48 trajectories, 192 rounds). \textbf{(a)}~Per-benchmark claimed (hatched) vs.\ valid (solid) speedups with all four individual LLM family markers overlaid, showing Arm~C's $4/4$ certification on unseen $12\times$-skew \texttt{B4}. \textbf{(b)}~\texttt{R1}$\to$\texttt{R4} valid speedup convergence and four-family $[\min,\max]$ envelopes. \textbf{(c)}~64-round gate interception breakdown and budget-normalized valid gain ($\Delta\times = \text{valid}-1$).}
  \Description{Double-column three-panel figure showing R1-to-R4 agentic co-design convergence across Arms A, B, and C, per-benchmark and per-family final valid speedup breakdown including unseen 12x-skew holdout, and cost-normalized efficiency metrics.}
  \label{fig:eval-dse}
\end{figure*}

We run \textbf{48 isolated trajectories} (192 co-design rounds; 280 Lean replays in 1.49\,s) over four benchmarks---known-workload \texttt{Dequant\allowbreak{}Prefetch} (\texttt{B1}), \texttt{Skewed\allowbreak{}MoENoC} (\texttt{B2}), and \texttt{HbfCxl\allowbreak{}Cache} (\texttt{B3}), plus from-scratch \texttt{Chiplet\allowbreak{}HeteroPipe} (\texttt{B4}, calibrated on uniform dev traffic with $+96$-cycle/$+20$\,W striping overhead and scored post-hoc on unseen zero-gap $12\times$-skew stress)---across four LLM families and three arms (Figure~\ref{fig:eval-dse}).

\noindent\textbf{Arm~A (Unconstrained Python):} Violates \textbf{50.0\% (32/64)} of rounds and \textbf{56.3\% (9/16)} of final picks ($\ge 50\%$ per family: 2/4 GPT-6, Gemini-4, DeepSeek; 3/4 Seed) via negative latencies, dropped tiles, NAND wearout, and 4/4 unstriped \texttt{B4} picks failing holdout skew. Claimed $4.74\times$ speedup falls to \textbf{$2.60\times$} valid ($+2.14\times$ phantom inflation, max $+5.01\times$; $3.35\times$ best-prior fallback).

\noindent\textbf{Arm~B ($\exists$-Trace) vs.\ Arm~C ($\forall$-Traffic Constructive Lean~4):} On \texttt{B1}--\texttt{B3}, Arm~B and Arm~C select identical valid designs (\textbf{12/12}: $4.54\times$ on \texttt{B1}, $5.35\times$ on \texttt{B2}, $2.89\times$ on \texttt{B3}, 0 violations), yet Arm~B wastes \textbf{21/64 (32.8\%)} of rounds exploring invalid proposals. On \texttt{B4}, unstriped routing ($5.72\times$) beats striped ($4.91\times$) on uniform dev and passes single-trace auditing (0\,bps slack); thus \textbf{3/4 Arm~B families} (all except GPT-6) overfit dev traffic and fail unseen $12\times$ skew ($1.98\times$ mean on \texttt{B4}; \textbf{3/16 [18.8\%]} violations, \textbf{$3.69\times$} overall valid). Checking $\forall$-traffic skew at compile time ($\sim 0.15$\,s, \textbf{20} pre-trace blocks), Arm~C incurs \textbf{0/64 wasted rounds} and \textbf{0/16 violations}, certifies \textbf{4/4} on \texttt{B4} ($4.91\times$), and achieves \textbf{$4.42\times$} valid speedup (\textbf{$1.70\times$} vs.\ A, \textbf{$+19.9\%$} vs.\ B), leading every round (\textbf{$4.23\times$} vs.\ $2.62\times$ at \texttt{R2}; $+1.09\times$ at \texttt{R3}).

\noindent\textbf{Token, Turn, and Wall-Clock Efficiency (Figure~\ref{fig:eval-dse}c):} Arm~C maximizes valid gain ($\Delta\times=\text{valid}-1$, $n=16$/arm) per 10K output tokens (\textbf{$1.25\times$} at $27.3$K vs.\ $1.19\times$ B, $0.54\times$ A---\textbf{$2.3\times$} vs.\ A) and per 10\,min final wall-clock (\textbf{$2.86\times$} at $12.0$\,min, 0/16 timeouts vs.\ $1.71\times$ B, $1.21\times$ A---\textbf{$2.4\times$} vs.\ A; retry-inclusive \textbf{$1.45\times$} vs.\ $1.38\times$/$0.85\times$), trading $+7$--$8$ turns ($26.2$ vs.\ $18.3$/$19.2$, $74.0\%$ cache hit) for zero waste and universal holdout soundness.

\subsection{RQ5: Perceus Native-C and Auditor Scaling plus TCB Mutation Audit}
\label{sec:eval-rq5}

\begin{figure}[t]
  \centering
  \includegraphics[width=\columnwidth]{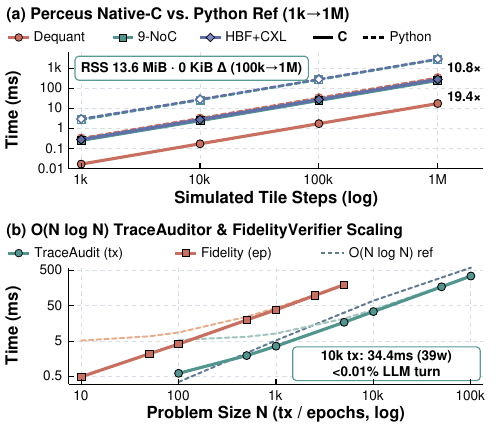}
  \caption{\textbf{(a)}~Perceus native-C vs.\ Python scaling ($1\text{k}\to 1\text{M}$ steps, $\sim 13.6$\,MiB RSS, $0$\,KiB $\Delta$ $100\text{k}\to 1\text{M}$). \textbf{(b)}~$O(N\log N)$ \texttt{TraceAuditor} ($100\to 100\text{k}$ tx) and \texttt{FidelityVerifier} ($10\to 5\text{k}$ ep) scaling.}
  \Description{Single-column dual scaling plot showing Perceus native-C runtime from 1k to 1M steps versus Python reference and O(N log N) TraceAuditor latency from 100 to 100k transactions.}
  \label{fig:eval-scaling}
\end{figure}

\begin{table}[t]
  \centering
  \caption{Core verification kernel TCB audit, semantic mutation kills, and off-TCB red-team falsification (\texttt{leanprover/lean4:v4.37.1}).}
  \label{tab:tcb}
  \scriptsize
  \setlength{\tabcolsep}{3.5pt}
  \begin{tabularx}{\columnwidth}{@{}lrX@{}}
    \toprule
    \textbf{Verification Metric} & \textbf{Result} & \textbf{Audited Guarantee} \\
    \midrule
    Core Verification Kernel TCB & 6,438 LoC & Category-free: 0 HW/op tokens, 16 bridges \\
    Master Bridge Theorems & 22 / 22 & Complete deductive spine (Appendix~\ref{app:theorems}) \\
    Kernel-Replayed Declarations & 4,039 & \texttt{0 sorry}, \texttt{0} custom axioms, \texttt{0} \texttt{native\_decide} \\
    Semantic Mutations Killed & 26 / 26 & 100\% killed (syntactic errors banned) \\
    Standalone LLM FPs Blocked & 5 / 5 & Falsified by cross-family red-team + Lean \\
    \bottomrule
  \end{tabularx}
\end{table}

\noindent\textbf{Perceus Native-C and Auditor Scaling (Figure~\ref{fig:eval-scaling}).}
Compile-time proof discharge eliminates runtime solver overhead. Over $1\text{k}\to 10\text{k}\to 100\text{k}\to 1\text{M}$ steps (5-run CPU medians, 100\% bit-exact parity across all 12 points), Perceus~C runs 100k/1M steps in \textbf{1.75/17.5\,ms} (dequant), \textbf{24.7/247.1\,ms} (9-node NoC), and \textbf{27.7/276.2\,ms} (3D HBF+CXL)---\ScaleSpeedupVsPy{} faster than bit-exact Python---while linear $\text{RC}=1$ ownership keeps RSS flat at $\sim 13.6$\,MiB (\textbf{0\,KiB} delta from $100\text{k}\to 1\text{M}$) with zero copy-expansion calls in generated C IR. Over $100\to 100\text{k}$ transactions, \texttt{TraceAuditor} scales cleanly as $O(N\log N)$: \textbf{34.4/39.0\,ms} (int/wall) at 10k tx ($<0.01\%$ of an LLM turn) and \ScaleAuditHundredK{} at 100k tx, while \texttt{FidelityVerifier} scales from $0.49$\,ms (10 epochs) to $38.9/197.7$\,ms (1k/5k JSON epochs; $21.0$\,ms in-memory) and warm Lean reflection checks deployments in $303.7$--$471.0$\,ms.

\noindent\textbf{TCB Verification and Mutation Audit (Table~\ref{tab:tcb}).}
Independent Lean~4 kernel replay verifies all \textbf{4,039} declarations (\textbf{22/22} bridges) inside \{\texttt{propext}, \texttt{Quot.sound}, \texttt{Classical.choice}\} (0 \texttt{sorry}, 0 custom axioms, 0 bare \texttt{native\_decide}), kills \textbf{26/26 (100\%)} semantic mutations, and falsifies \textbf{5/5} standalone-LLM false positives.

%% file: sections/sec8_related_conclusion.tex
\section{Discussion, Related Work, and Conclusion}
\label{sec:related}

\subsection{Discussion and Limitations}
\label{sec:limitations}

\textsc{ArchLean}'s formal guarantees are bounded by its external trust chain: \emph{silicon $\to$ simulator $\to$ exporter $\to$ disclosed Level-2 presets $\to$ Lean~4 kernel}. Lean mechanizes every deductive link from input traces and presets to verdicts, so guarantees remain conditioned on exporter parity and declared hardware parameters; likewise, physical conservation constrains reachable schedule envelopes rather than ranking intra-envelope policies (\texttt{LRU} vs.\ \texttt{FIFO}).

Second, retroactive auditing localizes component-level accounting defects and operating-regime boundaries in specific runs rather than invalidating full-paper architectural contributions; per-simulator attribution IDs for all 44 open-source simulators are omitted in this manuscript while maintainer disclosures are coordinated. Third, constructive \texttt{StdLib} currently targets structured memories, banked fabrics, and streaming pipelines, and our co-design study runs $n=1$ trajectory per benchmark--family--arm cell across four LLM families; speculative out-of-order templates, silicon-counter preset calibration, and multi-seed sweeps remain future work.

\subsection{Related Work}
\label{sec:related-work}

\begin{table}[t]
  \centering
  \caption{Comparison with prior simulation and formal verification methodologies ($\bullet$ = full mechanized support, $\diamond$ = partial/unverified, $\circ$ = unsupported).}
  \label{tab:related}
  \scriptsize
  \setlength{\tabcolsep}{1.8pt}
  \begin{tabularx}{\columnwidth}{@{}>{\raggedright\arraybackslash}Xccccccc@{}}
    \toprule
    \textbf{Methodology} & \textbf{Pre} & \textbf{Zoom} & \textbf{Audit} & \textbf{$\mathsf{P1/2}$} & \textbf{$[L,U]$} & \textbf{Ovrd} & \textbf{C} \\
    \midrule
    Cycle Sims (gem5~\cite{binkert2011gem5}) & $\bullet$ & $\circ$ & $\circ$ & $\circ$ & $\circ$ & $\circ$ & $\circ$ \\
    Analytical (Timeloop~\cite{parashar2019timeloop}, LLMCompass~\cite{zhang2024llmcompass}) & $\bullet$ & $\diamond$ & $\circ$ & $\circ$ & $\circ$ & $\diamond$ & $\bullet$ \\
    Ordering (PipeCheck~\cite{lustig2014pipecheck}, RTL2M$\mu$PATH~\cite{hsiao2024rtl2mupath}) & $\diamond$ & $\circ$ & $\circ$ & $\diamond$ & $\circ$ & $\circ$ & $\circ$ \\
    Formal HDLs (Kami~\cite{choi2017kami}, K\^{o}ika~\cite{bourgeat2020koika}) & $\circ$ & $\circ$ & $\circ$ & $\bullet$ & $\circ$ & $\circ$ & $\diamond$ \\
    Pure LLM Sim Audit & $\bullet$ & $\circ$ & $\diamond$ & $\circ$ & $\circ$ & $\circ$ & $\bullet$ \\
    \textbf{\textsc{ArchLean}} & $\bullet$ & $\bullet$ & $\bullet$ & $\bullet$ & $\bullet$ & $\bullet$ & $\bullet$ \\
    \bottomrule
  \end{tabularx}
\end{table}

\noindent\textbf{Simulators and Mappers.}
Cycle simulators~\cite{binkert2011gem5,li2020dramsim3,tavakkol2018mqsim}, domain-specific PIM, chiplet, flash, and serving tools~\cite{kim2022aquabolt,park2024attacc,heo2024neupims,oliveira2024mimdram,xie2025unindp,kim2025pimba,agrawal2024vidur,patel2024splitwise,cho2024llmservingsim,gu2025cent,li2026hbfcostsim,yang2025cxlmemsim,iff2025rapidchiplet,cai2024gemini,cai2025soma,laskar2025supermesh,qin2025halfring,yin2025simphony,qu2024cimmlc,wei2025prosperity,wei2026focus,li2025hyte,khadem2025dx100}, and analytical mappers~\cite{parashar2019timeloop,mei2021zigzag,samajdar2020scalesim,isaev2023calculon,zhang2024llmcompass,bambhaniya2024genz} lack mechanized conservation or zoom bounds (Table~\ref{tab:related}); \textsc{ArchLean} unifies both.

\noindent\textbf{Formal Hardware and Verified Systems.}
Kami, K\^{o}ika, and Filament~\cite{choi2017kami,bourgeat2020koika,nigam2023filament} verify RTL; PipeCheck, CheckMate, and RTL2M$\mu$PATH~\cite{lustig2014pipecheck,trippel2018checkmate,hsiao2024rtl2mupath} check ordering rather than throughput or thermal bounds. Our low-TCB kernel builds on Alive2, Cedar, Verus, Anvil, Veil, Lean~4, and Perceus~\cite{lopes2021alive2,cutler2024cedar,lattuada2024verus,sun2024anvil,pirlea2025veil,moura2021lean4,reinking2021perceus}.

\subsection{Conclusion}
\label{sec:conclusion}

\textsc{ArchLean} establishes a postulate-driven Lean~4 foundation on $\mathsf{P1},\mathsf{P2}$, lowering zero-proof models single-source to stream-equivalent native~C, auditing 44 simulators non-invasively, and eliminating conservation violations in agentic co-design. Future \emph{RTL-to-Envelope Bridges} can discharge Level-2 overrides directly against RTL counters.

\section*{Acknowledgments}
We thank the open-source computer architecture community for releasing public simulator artifacts that enable reproducible pre-RTL methodology studies. All audited discrepancies omit per-simulator attribution IDs pending responsible disclosure and reflect localized component or operating-regime observations rather than evaluations of complete papers.

%% file: sections/appendix.tex
\onecolumn
\section{Master Bridge Theorems (22 Kernel-Audited Proofs)}
\label{app:theorems}

Table~\ref{tab:app-theorems} enumerates all \textbf{22 Master Bridge Theorems} (16 in the core kernel, 1 in Level-2 workload presets, and 5 in the forward constructive library) replayed under independent Lean~4 kernel verification (\texttt{0} \texttt{sorry}, \texttt{0} custom axioms, and transitive axiom closure strictly inside \{\texttt{propext}, \texttt{Quot.sound}, \texttt{Classical.choice}\}). While the compiled environment contains $4{,}039$ checked theorem declarations ($\approx 84\%$ compiler-generated equation and arithmetic lemmas), these 22 theorems form the complete deductive bridge linking Postulates~$\mathsf{P1}$ and~$\mathsf{P2}$ to \textsc{ArchLean}'s auditors, interval verifiers, and single-source native-C simulators.
\footnotesize
\setlength{\tabcolsep}{4pt}
\begin{longtable}{@{}rll>{\raggedright\arraybackslash}p{6.5cm}@{}}
\caption{All 22 Master Bridge Theorems verified under independent Lean~4 kernel replay (\texttt{leanprover/lean4:v4.37.1}).}
\label{tab:app-theorems}\\
\toprule
\textbf{\#} & \textbf{Lean~4 Theorem Identifier} & \textbf{Source Module} & \textbf{Verified Mathematical Statement \& TCB Role} \\
\midrule
\endfirsthead
\toprule
\textbf{\#} & \textbf{Lean~4 Theorem Identifier} & \textbf{Source Module} & \textbf{Verified Mathematical Statement \& TCB Role} \\
\midrule
\endhead
\bottomrule
\endfoot
1 & \texttt{pigeonhole\_burst\_bound} & \texttt{Kernel/Postulates.lean} & Byte conservation over quantum $Q$ bounds burst/switch events by $\lceil B / Q \rceil$. \\
2 & \texttt{pointSpeedupBps\_in\_bounds} & \texttt{Kernel/Postulates.lean} & Outward-rounded floor/ceil integer-bps bounds enclose exact rational $(T_{\text{base}} - T_{\text{cand}})/T_{\text{base}}$ (paired with exact rational width predicate \texttt{exactRationalWidthLe}). \\
3 & \texttt{aggregate\_bw\_optimistic\_under\_skew} & \texttt{Kernel/MultiContention.lean} & Global aggregate bandwidth never exceeds hotspot port lower bound ($T_{\text{glob}} \le T_{\text{hot}}$). \\
4 & \texttt{aggregate\_bw\_strict\_iff} & \texttt{Kernel/MultiContention.lean} & Strict optimism ($T_{\text{glob}} < T_{\text{hot}}$) holds iff per-port traffic is strictly skewed beyond uniform ceil. \\
5 & \texttt{multiSender\_contention\_envelope\_sound} & \texttt{Kernel/MultiContention.lean} & Every valid multi-sender port/bank schedule executes inside $[\text{LB}, \text{UB}]$. \\
6 & \texttt{EnvelopeContract.certify\_sound} & \texttt{Kernel/Primitives.lean} & Unforgeable \texttt{VerifiedEnvelope} bounds hold for every valid execution of any \texttt{EnvelopeContract} plugin. \\
7 & \texttt{exclusiveState\_pigeonhole\_bound} & \texttt{Kernel/Primitives.lean} & Realized partition switches never exceed automaton fold or burst-aligned pigeonhole bound $\lceil V_{\text{align}}/Q_{\text{eff}} \rceil$. \\
8 & \texttt{periodicQuota\_fixed\_point\_bound} & \texttt{Kernel/Primitives.lean} & Blocking periodic drains satisfy wall-clock fixed point $\lceil W / (T_{\text{per}} - \tau_{\text{dr}}) \rceil + \lceil V_{\text{phys}} / Q_{\text{bytes}} \rceil$. \\
9 & \texttt{wavefrontFinish\_stages\_microbatches} & \texttt{Kernel/DesignExpr.lean} & Postulate $\mathsf{P1}$ causal wavefront across $P$ stages and $M$ microbatches equals $(M+P-1)\cdot d$ with $(P-1)\cdot d$ bubble. \\
10 & \texttt{DesignExpr.eval\_bounds\_sound} & \texttt{Kernel/DesignExpr.lean} & Compositional soundness of \texttt{leaf}|\texttt{seq}|\texttt{overlap}|\texttt{pipeline} interval evaluation. \\
11 & \texttt{DesignExpr.overlap\_hides\_slack} & \texttt{Kernel/DesignExpr.lean} & When $b.\mathrm{ub} \le a.\mathrm{lb}$, \texttt{overlap(a,b)} inherits $a$'s exact bounds and slack. \\
12 & \texttt{DesignExpr.exposedLeafSlacks\_zero\_of\_hidden} & \texttt{Kernel/DesignExpr.lean} & Every leaf in a dominated branch ($e.\mathrm{ub} \le \text{floor}$) receives exact \texttt{exposedSlack} $= 0$. \\
13 & \texttt{nodup\_dedupNatList} & \texttt{Kernel/TraceAuditor.lean} & Deduplicated transaction/expert ID lists contain no duplicates (used by causal and MoE proofs). \\
14 & \texttt{auditL1Trace\_ok\_implies\_valid} & \texttt{Kernel/TraceAuditor.lean} & Acceptance by $O(N\log N)$ \texttt{auditL1Trace} (incl.\ Kadane sweep) implies full $\mathsf{P1}\wedge\mathsf{P2}$ and resource-cap validity. \\
15 & \texttt{bindTraceAttestation\_ok\_implies\_parity} & \texttt{Kernel/FidelityVerifier.lean} & Whole-tree traced critical cycles and aggregate bytes equal audited trace summary (blocks multi-leaf double counting). \\
16 & \texttt{verifyFidelity\_sound} & \texttt{Kernel/FidelityVerifier.lean} & End-to-end soundness of four-way verdict classification and exact rational width gate. \\
17 & \texttt{moe\_active\_experts\_pigeonhole\_lb} & \texttt{Presets/WorkloadPresets.lean} & Any non-empty MoE batch with $\text{top-}k \le E$ distinct picks activates at least $\min(k, E)$ distinct experts. \\
18 & \texttt{zoomOut\_envelope\_sound} & \texttt{StdLib/Zoom.lean} & Linear pipeline \texttt{.zoomOut} interval contains every cycle-exact execution trace. \\
19 & \texttt{runZoomInStream\_eq\_simExact} & \texttt{StdLib/SimGen.lean} & Lean stream-loop equivalence to functional \texttt{simExact} (Perceus native-C parity verified across 100k-step gates). \\
20 & \texttt{archGraph\_zoomOut\_envelope\_sound} & \texttt{StdLib/Graph.lean} & General fork-join \texttt{ArchGraph} DAG \texttt{.zoomOut} envelope contains all valid schedules under arbitration. \\
21 & \texttt{runGraphStream\_eq\_simGraphExact} & \texttt{StdLib/GraphSimGen.lean} & Lean DAG stream-loop equivalence to \texttt{simGraphExact} (Perceus native-C parity verified across 100k-step gates). \\
22 & \texttt{auditGraphL1Trace\_ok\_implies\_valid} & \texttt{StdLib/GraphSimGen.lean} & \texttt{auditGraphL1Trace = .ok} implies graph/workload validity, resource bounds, $[T_{\text{LB}}, T_{\text{UB}}]$ containment, and an inner trace certificate. \\
\end{longtable}
\twocolumn

%% file: main.bbl
\begin{thebibliography}{45}


\ifx \showCODEN    \undefined \def \showCODEN     #1{\unskip}     \fi
\ifx \showISBNx    \undefined \def \showISBNx     #1{\unskip}     \fi
\ifx \showISBNxiii \undefined \def \showISBNxiii  #1{\unskip}     \fi
\ifx \showISSN     \undefined \def \showISSN      #1{\unskip}     \fi
\ifx \showLCCN     \undefined \def \showLCCN      #1{\unskip}     \fi
\ifx \shownote     \undefined \def \shownote      #1{#1}          \fi
\ifx \showarticletitle \undefined \def \showarticletitle #1{#1}   \fi
\ifx \showURL      \undefined \def \showURL       {\relax}        \fi
\providecommand\bibfield[2]{#2}
\providecommand\bibinfo[2]{#2}
\providecommand\natexlab[1]{#1}
\providecommand\showeprint[2][]{arXiv:#2}
\makeatletter
\@ifundefined{NAT@parse@date}{}{\let\NAT@parse@date@orig\NAT@parse@date}
\@ifundefined{NAT@parse@date}{}{\def\NAT@parse@date#1#2#3#4#5#6@@{\NAT@parse@date@orig#1#2#3#4#5#6@@\def\NAT@tempyear{0000}\def\NAT@tempexlab{{?}}\ifx\NAT@year\NAT@tempyear\ifx\NAT@exlab\NAT@tempexlab\def\NAT@date{[n.\,d.]}\else\edef\NAT@date{[n.\,d.]\NAT@exlab}\fi\fi}}
\makeatother

\bibitem[Agrawal et~al\mbox{.}(2024)]%
        {agrawal2024vidur}
\bibfield{author}{\bibinfo{person}{Amey Agrawal}, \bibinfo{person}{Nitin
  Kedia}, \bibinfo{person}{Jayashree Mohan}, \bibinfo{person}{Ashish Panwar},
  \bibinfo{person}{Nipun Kwatra}, \bibinfo{person}{Bhargav~S. Gulavani},
  \bibinfo{person}{Alexey Tumanov}, {and} \bibinfo{person}{Ramachandran
  Ramjee}.} \bibinfo{year}{2024}\natexlab{}.
\newblock \showarticletitle{Vidur: A Large-Scale Simulation Framework for {LLM}
  Inference}. In \bibinfo{booktitle}{\emph{Proceedings of Machine Learning and
  Systems (MLSys)}}, Vol.~\bibinfo{volume}{6}. \bibinfo{publisher}{MLSys},
  \bibinfo{address}{Santa Clara, CA, USA}, \bibinfo{pages}{351--366}.
\newblock
\urldef\tempurl%
\url{https://proceedings.mlsys.org/paper_files/paper/2024/file/b74a8de47d2b3c928360e0a011f48351-Paper-Conference.pdf}
\showURL{%
\tempurl}


\bibitem[Bambhaniya et~al\mbox{.}(2024)]%
        {bambhaniya2024genz}
\bibfield{author}{\bibinfo{person}{Abhimanyu Bambhaniya},
  \bibinfo{person}{Ritik Raj}, \bibinfo{person}{Geonhwa Jeong},
  \bibinfo{person}{Souvik Kundu}, \bibinfo{person}{Sudarshan Srinivasan},
  \bibinfo{person}{Suvinay Subramanian}, \bibinfo{person}{Midhilesh
  Elavazhagan}, \bibinfo{person}{Madhu Kumar}, {and} \bibinfo{person}{Tushar
  Krishna}.} \bibinfo{year}{2024}\natexlab{}.
\newblock \bibinfo{title}{Demystifying {AI} Platform Design for Distributed
  Inference of Next-Generation {LLM} Models}.
\newblock \bibinfo{howpublished}{arXiv preprint arXiv:2406.01698}.
\newblock
\urldef\tempurl%
\url{https://arxiv.org/abs/2406.01698}
\showURL{%
\tempurl}


\bibitem[Binkert et~al\mbox{.}(2011)]%
        {binkert2011gem5}
\bibfield{author}{\bibinfo{person}{Nathan Binkert}, \bibinfo{person}{Bradford
  Beckmann}, \bibinfo{person}{Gabriel Black}, \bibinfo{person}{Steven~K.
  Reinhardt}, \bibinfo{person}{Ali Saidi}, \bibinfo{person}{Arkaprava Basu},
  \bibinfo{person}{Joel Hestness}, \bibinfo{person}{Derek~R. Hower},
  \bibinfo{person}{Tushar Krishna}, \bibinfo{person}{Somayeh Sardashti},
  \bibinfo{person}{Rathijit Sen}, \bibinfo{person}{Korey Sewell},
  \bibinfo{person}{Muhammad Shoaib}, \bibinfo{person}{Nilay Vaish},
  \bibinfo{person}{Mark~D. Hill}, {and} \bibinfo{person}{David~A. Wood}.}
  \bibinfo{year}{2011}\natexlab{}.
\newblock \showarticletitle{The {gem5} Simulator}.
\newblock \bibinfo{journal}{\emph{ACM SIGARCH Computer Architecture News}}
  \bibinfo{volume}{39}, \bibinfo{number}{2} (\bibinfo{year}{2011}),
  \bibinfo{pages}{1--7}.
\newblock
\href{https://doi.org/10.1145/2024716.2024718}{doi:\nolinkurl{10.1145/2024716.2024718}}


\bibitem[Bourgeat et~al\mbox{.}(2020)]%
        {bourgeat2020koika}
\bibfield{author}{\bibinfo{person}{Thomas Bourgeat},
  \bibinfo{person}{Cl{\'e}ment Pit-Claudel}, \bibinfo{person}{Adam Chlipala},
  {and} \bibinfo{person}{Arvind}.} \bibinfo{year}{2020}\natexlab{}.
\newblock \showarticletitle{The Essence of {Bluespec}: A Core Language for
  Rule-Based Hardware Design}. In \bibinfo{booktitle}{\emph{Proceedings of the
  41st ACM SIGPLAN International Conference on Programming Language Design and
  Implementation (PLDI)}}. \bibinfo{publisher}{ACM}, \bibinfo{address}{New
  York, NY, USA}, \bibinfo{pages}{243--257}.
\newblock
\href{https://doi.org/10.1145/3385412.3385965}{doi:\nolinkurl{10.1145/3385412.3385965}}


\bibitem[Cai et~al\mbox{.}(2025)]%
        {cai2025soma}
\bibfield{author}{\bibinfo{person}{Jingwei Cai}, \bibinfo{person}{Xuan Wang},
  \bibinfo{person}{Mingyu Gao}, \bibinfo{person}{Sen Peng},
  \bibinfo{person}{Zijian Zhu}, \bibinfo{person}{Yuchen Wei},
  \bibinfo{person}{Zuotong Wu}, {and} \bibinfo{person}{Kaisheng Ma}.}
  \bibinfo{year}{2025}\natexlab{}.
\newblock \showarticletitle{{SoMa}: Identifying, Exploring, and Understanding
  the {DRAM} Communication Scheduling Space for {DNN} Accelerators}. In
  \bibinfo{booktitle}{\emph{Proceedings of the 31st IEEE International
  Symposium on High-Performance Computer Architecture (HPCA)}}.
  \bibinfo{publisher}{IEEE}, \bibinfo{address}{Piscataway, NJ, USA},
  \bibinfo{pages}{533--548}.
\newblock
\href{https://doi.org/10.1109/HPCA61900.2025.00048}{doi:\nolinkurl{10.1109/HPCA61900.2025.00048}}


\bibitem[Cai et~al\mbox{.}(2024)]%
        {cai2024gemini}
\bibfield{author}{\bibinfo{person}{Jingwei Cai}, \bibinfo{person}{Zuotong Wu},
  \bibinfo{person}{Sen Peng}, \bibinfo{person}{Yuchen Wei},
  \bibinfo{person}{Zhanhong Tan}, \bibinfo{person}{Guiming Shi}, {and}
  \bibinfo{person}{Mingyu Gao}.} \bibinfo{year}{2024}\natexlab{}.
\newblock \showarticletitle{Gemini: Mapping and Architecture Co-Exploration for
  Large-Scale {DNN} Chiplet Accelerators}. In
  \bibinfo{booktitle}{\emph{Proceedings of the 30th IEEE International
  Symposium on High-Performance Computer Architecture (HPCA)}}.
  \bibinfo{publisher}{IEEE}, \bibinfo{address}{Piscataway, NJ, USA},
  \bibinfo{pages}{156--171}.
\newblock
\href{https://doi.org/10.1109/HPCA57654.2024.00022}{doi:\nolinkurl{10.1109/HPCA57654.2024.00022}}


\bibitem[Cho et~al\mbox{.}(2024)]%
        {cho2024llmservingsim}
\bibfield{author}{\bibinfo{person}{Jaehong Cho}, \bibinfo{person}{Minsu Kim},
  \bibinfo{person}{Hyunmin Choi}, \bibinfo{person}{Guseul Heo}, {and}
  \bibinfo{person}{Jongse Park}.} \bibinfo{year}{2024}\natexlab{}.
\newblock \showarticletitle{{LLMServingSim}: A {HW/SW} Co-Simulation
  Infrastructure for {LLM} Inference Serving at Scale}. In
  \bibinfo{booktitle}{\emph{Proceedings of the IEEE International Symposium on
  Workload Characterization (IISWC)}}. \bibinfo{publisher}{IEEE},
  \bibinfo{address}{Piscataway, NJ, USA}, \bibinfo{pages}{15--29}.
\newblock
\href{https://doi.org/10.1109/IISWC63097.2024.00012}{doi:\nolinkurl{10.1109/IISWC63097.2024.00012}}


\bibitem[Choi et~al\mbox{.}(2017)]%
        {choi2017kami}
\bibfield{author}{\bibinfo{person}{Joonwon Choi}, \bibinfo{person}{Muralidaran
  Vijayaraghavan}, \bibinfo{person}{Benjamin Sherman}, \bibinfo{person}{Adam
  Chlipala}, {and} \bibinfo{person}{Arvind}.} \bibinfo{year}{2017}\natexlab{}.
\newblock \showarticletitle{Kami: A Platform for High-Level Parametric Hardware
  Specification and Its Modular Verification}.
\newblock \bibinfo{journal}{\emph{Proceedings of the ACM on Programming
  Languages (ICFP)}} \bibinfo{volume}{1}, \bibinfo{number}{ICFP}, Article
  \bibinfo{articleno}{24} (\bibinfo{year}{2017}), \bibinfo{numpages}{30}~pages.
\newblock
\href{https://doi.org/10.1145/3110268}{doi:\nolinkurl{10.1145/3110268}}


\bibitem[Cutler et~al\mbox{.}(2024)]%
        {cutler2024cedar}
\bibfield{author}{\bibinfo{person}{Joseph~W. Cutler}, \bibinfo{person}{Craig
  Disselkoen}, \bibinfo{person}{Aaron Eline}, \bibinfo{person}{Shaobo He},
  \bibinfo{person}{Kyle Headley}, \bibinfo{person}{Michael Hicks},
  \bibinfo{person}{Kesha Hietala}, \bibinfo{person}{Eleftherios Ioannidis},
  \bibinfo{person}{John Kastner}, \bibinfo{person}{Anwar Mamat},
  \bibinfo{person}{Darin McAdams}, \bibinfo{person}{Matt McCutchen},
  \bibinfo{person}{Neha Rungta}, \bibinfo{person}{Emina Torlak}, {and}
  \bibinfo{person}{Andrew Wells}.} \bibinfo{year}{2024}\natexlab{}.
\newblock \showarticletitle{Cedar: A New Language for Expressive, Fast, Safe,
  and Analyzable Authorization}.
\newblock \bibinfo{journal}{\emph{Proceedings of the ACM on Programming
  Languages (OOPSLA)}} \bibinfo{volume}{8}, \bibinfo{number}{OOPSLA1}, Article
  \bibinfo{articleno}{118} (\bibinfo{year}{2024}),
  \bibinfo{numpages}{28}~pages.
\newblock
\href{https://doi.org/10.1145/3649835}{doi:\nolinkurl{10.1145/3649835}}


\bibitem[de~Moura and Ullrich(2021)]%
        {moura2021lean4}
\bibfield{author}{\bibinfo{person}{Leonardo de Moura} {and}
  \bibinfo{person}{Sebastian Ullrich}.} \bibinfo{year}{2021}\natexlab{}.
\newblock \showarticletitle{The {Lean 4} Theorem Prover and Programming
  Language}. In \bibinfo{booktitle}{\emph{Proceedings of the 28th International
  Conference on Automated Deduction (CADE)}}. \bibinfo{publisher}{Springer},
  \bibinfo{address}{Cham, Switzerland}, \bibinfo{pages}{625--635}.
\newblock
\href{https://doi.org/10.1007/978-3-030-79876-5_37}{doi:\nolinkurl{10.1007/978-3-030-79876-5_37}}


\bibitem[Gu et~al\mbox{.}(2025)]%
        {gu2025cent}
\bibfield{author}{\bibinfo{person}{Yufeng Gu}, \bibinfo{person}{Alireza
  Khadem}, \bibinfo{person}{Sumanth Umesh}, \bibinfo{person}{Ning Liang},
  \bibinfo{person}{Xavier Servot}, \bibinfo{person}{Onur Mutlu},
  \bibinfo{person}{Ravi Iyer}, {and} \bibinfo{person}{Reetuparna Das}.}
  \bibinfo{year}{2025}\natexlab{}.
\newblock \showarticletitle{{PIM} Is All You Need: A {CXL}-Enabled {GPU}-Free
  System for Large Language Model Inference}. In
  \bibinfo{booktitle}{\emph{Proceedings of the 30th ACM International
  Conference on Architectural Support for Programming Languages and Operating
  Systems (ASPLOS)}}. \bibinfo{publisher}{ACM}, \bibinfo{address}{New York, NY,
  USA}, \bibinfo{pages}{862--881}.
\newblock
\href{https://doi.org/10.1145/3676641.3716267}{doi:\nolinkurl{10.1145/3676641.3716267}}


\bibitem[Heo et~al\mbox{.}(2024)]%
        {heo2024neupims}
\bibfield{author}{\bibinfo{person}{Guseul Heo}, \bibinfo{person}{Sangyeop Lee},
  \bibinfo{person}{Jaehong Cho}, \bibinfo{person}{Hyunmin Choi},
  \bibinfo{person}{Sanghyeon Lee}, \bibinfo{person}{Hyungkyu Ham},
  \bibinfo{person}{Gwangsun Kim}, \bibinfo{person}{Divya Mahajan}, {and}
  \bibinfo{person}{Jongse Park}.} \bibinfo{year}{2024}\natexlab{}.
\newblock \showarticletitle{{NeuPIMs}: {NPU}-{PIM} Heterogeneous Acceleration
  for Batched {LLM} Inferencing}. In \bibinfo{booktitle}{\emph{Proceedings of
  the 29th ACM International Conference on Architectural Support for
  Programming Languages and Operating Systems (ASPLOS)}}.
  \bibinfo{publisher}{ACM}, \bibinfo{address}{New York, NY, USA},
  \bibinfo{pages}{722--735}.
\newblock
\href{https://doi.org/10.1145/3620666.3651380}{doi:\nolinkurl{10.1145/3620666.3651380}}


\bibitem[Hsiao et~al\mbox{.}(2024)]%
        {hsiao2024rtl2mupath}
\bibfield{author}{\bibinfo{person}{Yao Hsiao}, \bibinfo{person}{Nikos
  Nikoleris}, \bibinfo{person}{Artem Khyzha}, \bibinfo{person}{Dominic~P.
  Mulligan}, \bibinfo{person}{Gustavo Petri}, \bibinfo{person}{Christopher~W.
  Fletcher}, {and} \bibinfo{person}{Caroline Trippel}.}
  \bibinfo{year}{2024}\natexlab{}.
\newblock \showarticletitle{{RTL2M$\mu$PATH}: Multi-$\mu${PATH} Synthesis with
  Applications to Hardware Security Verification}. In
  \bibinfo{booktitle}{\emph{Proceedings of the 57th IEEE/ACM International
  Symposium on Microarchitecture (MICRO)}}. \bibinfo{publisher}{IEEE},
  \bibinfo{address}{Piscataway, NJ, USA}, \bibinfo{pages}{507--522}.
\newblock
\href{https://doi.org/10.1109/MICRO61859.2024.00045}{doi:\nolinkurl{10.1109/MICRO61859.2024.00045}}


\bibitem[Iff et~al\mbox{.}(2025)]%
        {iff2025rapidchiplet}
\bibfield{author}{\bibinfo{person}{Patrick Iff}, \bibinfo{person}{Benigna
  Bruggmann}, \bibinfo{person}{Blaise Morel}, \bibinfo{person}{Maciej Besta},
  \bibinfo{person}{Luca Benini}, {and} \bibinfo{person}{Torsten Hoefler}.}
  \bibinfo{year}{2025}\natexlab{}.
\newblock \showarticletitle{{RapidChiplet}: A Toolchain for Rapid Design Space
  Exploration of Inter-Chiplet Interconnects}. In
  \bibinfo{booktitle}{\emph{Proceedings of the 22nd ACM International
  Conference on Computing Frontiers (CF)}}. \bibinfo{publisher}{ACM},
  \bibinfo{address}{New York, NY, USA}, \bibinfo{pages}{168--171}.
\newblock
\href{https://doi.org/10.1145/3719276.3725170}{doi:\nolinkurl{10.1145/3719276.3725170}}


\bibitem[Isaev et~al\mbox{.}(2023)]%
        {isaev2023calculon}
\bibfield{author}{\bibinfo{person}{Mikhail Isaev}, \bibinfo{person}{Nic
  McDonald}, \bibinfo{person}{Larry Dennison}, {and} \bibinfo{person}{Rich
  Vuduc}.} \bibinfo{year}{2023}\natexlab{}.
\newblock \showarticletitle{Calculon: A Methodology and Tool for High-Level
  Co-Design of Systems and Large Language Models}. In
  \bibinfo{booktitle}{\emph{Proceedings of the International Conference for
  High Performance Computing, Networking, Storage and Analysis (SC)}}.
  \bibinfo{publisher}{ACM}, \bibinfo{address}{New York, NY, USA}, Article
  \bibinfo{articleno}{71}, \bibinfo{numpages}{14}~pages.
\newblock
\href{https://doi.org/10.1145/3581784.3607102}{doi:\nolinkurl{10.1145/3581784.3607102}}


\bibitem[Khadem et~al\mbox{.}(2025)]%
        {khadem2025dx100}
\bibfield{author}{\bibinfo{person}{Alireza Khadem},
  \bibinfo{person}{Kamalavasan Kamalakkannan}, \bibinfo{person}{Zhenyan Zhu},
  \bibinfo{person}{Akash Poptani}, \bibinfo{person}{Yufeng Gu},
  \bibinfo{person}{Jered~Benjamin Dominguez-Trujillo}, \bibinfo{person}{Nishil
  Talati}, \bibinfo{person}{Daichi Fujiki}, \bibinfo{person}{Scott~A. Mahlke},
  \bibinfo{person}{Galen~M. Shipman}, {and} \bibinfo{person}{Reetuparna Das}.}
  \bibinfo{year}{2025}\natexlab{}.
\newblock \showarticletitle{{DX100}: Programmable Data Access Accelerator for
  Indirection}. In \bibinfo{booktitle}{\emph{Proceedings of the 52nd Annual
  International Symposium on Computer Architecture (ISCA)}}.
  \bibinfo{publisher}{ACM}, \bibinfo{address}{New York, NY, USA},
  \bibinfo{pages}{1641--1658}.
\newblock
\href{https://doi.org/10.1145/3695053.3731015}{doi:\nolinkurl{10.1145/3695053.3731015}}


\bibitem[Kim et~al\mbox{.}(2022)]%
        {kim2022aquabolt}
\bibfield{author}{\bibinfo{person}{Jin~Hyun Kim}, \bibinfo{person}{Shin-Haeng
  Kang}, \bibinfo{person}{Sukhan Lee}, \bibinfo{person}{Hyeonsu Kim},
  \bibinfo{person}{Yuhwan Ro}, \bibinfo{person}{Seungwon Lee},
  \bibinfo{person}{David Wang}, \bibinfo{person}{Jihyun Choi},
  \bibinfo{person}{Jinin So}, \bibinfo{person}{YeonGon Cho},
  \bibinfo{person}{JoonHo Song}, \bibinfo{person}{Jeonghyeon Cho},
  \bibinfo{person}{Kyomin Sohn}, {and} \bibinfo{person}{Nam~Sung Kim}.}
  \bibinfo{year}{2022}\natexlab{}.
\newblock \showarticletitle{Aquabolt-{XL} {HBM2}-{PIM}, {LPDDR5}-{PIM} With
  In-Memory Processing, and {AXDIMM} With Acceleration Buffer}.
\newblock \bibinfo{journal}{\emph{IEEE Micro}} \bibinfo{volume}{42},
  \bibinfo{number}{3} (\bibinfo{year}{2022}), \bibinfo{pages}{20--30}.
\newblock
\href{https://doi.org/10.1109/MM.2022.3164651}{doi:\nolinkurl{10.1109/MM.2022.3164651}}


\bibitem[Kim et~al\mbox{.}(2025)]%
        {kim2025pimba}
\bibfield{author}{\bibinfo{person}{Wonung Kim}, \bibinfo{person}{Yubin Lee},
  \bibinfo{person}{Yoonsung Kim}, \bibinfo{person}{Jinwoo Hwang},
  \bibinfo{person}{Seongryong Oh}, \bibinfo{person}{Jiyong Jung},
  \bibinfo{person}{Aziz Huseynov}, \bibinfo{person}{Woong~Gyu Park},
  \bibinfo{person}{Chang~Hyun Park}, \bibinfo{person}{Divya Mahajan}, {and}
  \bibinfo{person}{Jongse Park}.} \bibinfo{year}{2025}\natexlab{}.
\newblock \bibinfo{title}{Pimba: A Processing-in-Memory Acceleration for
  Post-Transformer Large Language Model Serving}.
\newblock \bibinfo{howpublished}{Proceedings of the 58th IEEE/ACM International
  Symposium on Microarchitecture (MICRO), arXiv preprint arXiv:2507.10178}.
\newblock
\urldef\tempurl%
\url{https://arxiv.org/abs/2507.10178}
\showURL{%
\tempurl}


\bibitem[Laskar et~al\mbox{.}(2025)]%
        {laskar2025supermesh}
\bibfield{author}{\bibinfo{person}{Sabuj Laskar}, \bibinfo{person}{Pranati
  Majhi}, \bibinfo{person}{Abdullah Muzahid}, {and} \bibinfo{person}{Eun~Jung
  Kim}.} \bibinfo{year}{2025}\natexlab{}.
\newblock \showarticletitle{{SuperMesh}: Energy-Efficient Collective
  Communications for Accelerators}. In \bibinfo{booktitle}{\emph{Proceedings of
  the 58th IEEE/ACM International Symposium on Microarchitecture (MICRO)}}.
  \bibinfo{publisher}{ACM}, \bibinfo{address}{New York, NY, USA},
  \bibinfo{pages}{1640--1655}.
\newblock
\href{https://doi.org/10.1145/3725843.3756085}{doi:\nolinkurl{10.1145/3725843.3756085}}


\bibitem[Lattuada et~al\mbox{.}(2024)]%
        {lattuada2024verus}
\bibfield{author}{\bibinfo{person}{Andrea Lattuada}, \bibinfo{person}{Travis
  Hance}, \bibinfo{person}{Jay Bosamiya}, \bibinfo{person}{Matthias Brun},
  \bibinfo{person}{Chanhee Cho}, \bibinfo{person}{Hayley LeBlanc},
  \bibinfo{person}{Pranav Srinivasan}, \bibinfo{person}{Reto Achermann},
  \bibinfo{person}{Tej Chajed}, \bibinfo{person}{Chris Hawblitzel},
  \bibinfo{person}{Jon Howell}, \bibinfo{person}{Jacob~R. Lorch},
  \bibinfo{person}{Oded Padon}, {and} \bibinfo{person}{Bryan Parno}.}
  \bibinfo{year}{2024}\natexlab{}.
\newblock \showarticletitle{Verus: A Practical Foundation for Systems
  Verification}. In \bibinfo{booktitle}{\emph{Proceedings of the ACM SIGOPS
  30th Symposium on Operating Systems Principles (SOSP)}}.
  \bibinfo{publisher}{ACM}, \bibinfo{address}{New York, NY, USA},
  \bibinfo{pages}{438--454}.
\newblock
\href{https://doi.org/10.1145/3694715.3695952}{doi:\nolinkurl{10.1145/3694715.3695952}}


\bibitem[Li et~al\mbox{.}(2020)]%
        {li2020dramsim3}
\bibfield{author}{\bibinfo{person}{Shang Li}, \bibinfo{person}{Zhiyuan Yang},
  \bibinfo{person}{Dhiraj Reddy}, \bibinfo{person}{Ankur Srivastava}, {and}
  \bibinfo{person}{Bruce Jacob}.} \bibinfo{year}{2020}\natexlab{}.
\newblock \showarticletitle{{DRAMsim3}: A Cycle-Accurate, Thermal-Capable
  {DRAM} Simulator}.
\newblock \bibinfo{journal}{\emph{IEEE Computer Architecture Letters}}
  \bibinfo{volume}{19}, \bibinfo{number}{2} (\bibinfo{year}{2020}),
  \bibinfo{pages}{106--109}.
\newblock
\href{https://doi.org/10.1109/LCA.2020.2973991}{doi:\nolinkurl{10.1109/LCA.2020.2973991}}


\bibitem[Li et~al\mbox{.}(2026)]%
        {li2026hbfcostsim}
\bibfield{author}{\bibinfo{person}{Taixin Li}, \bibinfo{person}{Yuhan Que},
  \bibinfo{person}{Tianyu Liao}, \bibinfo{person}{Zekai Chen},
  \bibinfo{person}{Xiangqi Dong}, \bibinfo{person}{Yu Wang},
  \bibinfo{person}{Huazhong Yang}, {and} \bibinfo{person}{Xueqing Li}.}
  \bibinfo{year}{2026}\natexlab{}.
\newblock \bibinfo{title}{Is High-Bandwidth Flash Cost-Effective? A Cross-Layer
  Analysis of When and Where It Pays Off in {LLM} Serving}.
\newblock \bibinfo{howpublished}{arXiv preprint arXiv:2612.03685}.
\newblock
\urldef\tempurl%
\url{https://arxiv.org/abs/2612.03685}
\showURL{%
\tempurl}


\bibitem[Li et~al\mbox{.}(2025)]%
        {li2025hyte}
\bibfield{author}{\bibinfo{person}{Xintong Li}, \bibinfo{person}{Zhiyao Li},
  {and} \bibinfo{person}{Mingyu Gao}.} \bibinfo{year}{2025}\natexlab{}.
\newblock \showarticletitle{{HYTE}: Flexible Tiling for Sparse Accelerators via
  Hybrid Static-Dynamic Approaches}. In \bibinfo{booktitle}{\emph{Proceedings
  of the 52nd Annual International Symposium on Computer Architecture (ISCA)}}.
  \bibinfo{publisher}{ACM}, \bibinfo{address}{New York, NY, USA},
  \bibinfo{pages}{1613--1626}.
\newblock
\href{https://doi.org/10.1145/3695053.3731044}{doi:\nolinkurl{10.1145/3695053.3731044}}


\bibitem[Lopes et~al\mbox{.}(2021)]%
        {lopes2021alive2}
\bibfield{author}{\bibinfo{person}{Nuno~P. Lopes}, \bibinfo{person}{Juneyoung
  Lee}, \bibinfo{person}{Chung-Kil Hur}, \bibinfo{person}{Zhengyang Liu}, {and}
  \bibinfo{person}{John Regehr}.} \bibinfo{year}{2021}\natexlab{}.
\newblock \showarticletitle{Alive2: Bounded Translation Validation for {LLVM}}.
  In \bibinfo{booktitle}{\emph{Proceedings of the 42nd ACM SIGPLAN
  International Conference on Programming Language Design and Implementation
  (PLDI)}}. \bibinfo{publisher}{ACM}, \bibinfo{address}{New York, NY, USA},
  \bibinfo{pages}{65--79}.
\newblock
\href{https://doi.org/10.1145/3453483.3454030}{doi:\nolinkurl{10.1145/3453483.3454030}}


\bibitem[Lustig et~al\mbox{.}(2014)]%
        {lustig2014pipecheck}
\bibfield{author}{\bibinfo{person}{Daniel Lustig}, \bibinfo{person}{Michael
  Pellauer}, {and} \bibinfo{person}{Margaret Martonosi}.}
  \bibinfo{year}{2014}\natexlab{}.
\newblock \showarticletitle{{PipeCheck}: Specifying and Verifying
  Microarchitectural Enforcement of Memory Consistency Models}. In
  \bibinfo{booktitle}{\emph{Proceedings of the 47th Annual IEEE/ACM
  International Symposium on Microarchitecture (MICRO)}}.
  \bibinfo{publisher}{IEEE}, \bibinfo{address}{Piscataway, NJ, USA},
  \bibinfo{pages}{635--646}.
\newblock
\href{https://doi.org/10.1109/MICRO.2014.38}{doi:\nolinkurl{10.1109/MICRO.2014.38}}


\bibitem[Mei et~al\mbox{.}(2021)]%
        {mei2021zigzag}
\bibfield{author}{\bibinfo{person}{Linyan Mei}, \bibinfo{person}{Pouya
  Houshmand}, \bibinfo{person}{Vikram Jain}, \bibinfo{person}{Sebastian
  Giraldo}, {and} \bibinfo{person}{Marian Verhelst}.}
  \bibinfo{year}{2021}\natexlab{}.
\newblock \showarticletitle{{ZigZag}: Enlarging Joint Architecture-Mapping
  Design Space Exploration for {DNN} Accelerators}.
\newblock \bibinfo{journal}{\emph{IEEE Trans. Comput.}} \bibinfo{volume}{70},
  \bibinfo{number}{8} (\bibinfo{year}{2021}), \bibinfo{pages}{1160--1174}.
\newblock
\href{https://doi.org/10.1109/TC.2021.3059962}{doi:\nolinkurl{10.1109/TC.2021.3059962}}


\bibitem[Nigam et~al\mbox{.}(2023)]%
        {nigam2023filament}
\bibfield{author}{\bibinfo{person}{Rachit Nigam}, \bibinfo{person}{Pedro
  Henrique~Azevedo de Amorim}, {and} \bibinfo{person}{Adrian Sampson}.}
  \bibinfo{year}{2023}\natexlab{}.
\newblock \showarticletitle{Modular Hardware Design with Timeline Types}.
\newblock \bibinfo{journal}{\emph{Proceedings of the ACM on Programming
  Languages (PLDI)}} \bibinfo{volume}{7}, \bibinfo{number}{PLDI}, Article
  \bibinfo{articleno}{120} (\bibinfo{year}{2023}),
  \bibinfo{numpages}{25}~pages.
\newblock
\href{https://doi.org/10.1145/3591234}{doi:\nolinkurl{10.1145/3591234}}


\bibitem[Oliveira et~al\mbox{.}(2024)]%
        {oliveira2024mimdram}
\bibfield{author}{\bibinfo{person}{Geraldo~F. Oliveira},
  \bibinfo{person}{Ataberk Olgun}, \bibinfo{person}{Abdullah~Giray
  Ya{\u{g}}l{\i}kc{\i}}, \bibinfo{person}{F.~Nisa Bostanc{\i}},
  \bibinfo{person}{Juan G{\'o}mez-Luna}, \bibinfo{person}{Saugata Ghose}, {and}
  \bibinfo{person}{Onur Mutlu}.} \bibinfo{year}{2024}\natexlab{}.
\newblock \showarticletitle{{MIMDRAM}: An End-to-End Processing-Using-{DRAM}
  System for High-Throughput, Energy-Efficient and Programmer-Transparent
  Multiple-Instruction Multiple-Data Computing}. In
  \bibinfo{booktitle}{\emph{Proceedings of the 30th IEEE International
  Symposium on High-Performance Computer Architecture (HPCA)}}.
  \bibinfo{publisher}{IEEE}, \bibinfo{address}{Piscataway, NJ, USA},
  \bibinfo{pages}{186--203}.
\newblock
\href{https://doi.org/10.1109/HPCA57654.2024.00024}{doi:\nolinkurl{10.1109/HPCA57654.2024.00024}}


\bibitem[Parashar et~al\mbox{.}(2019)]%
        {parashar2019timeloop}
\bibfield{author}{\bibinfo{person}{Angshuman Parashar},
  \bibinfo{person}{Priyanka Raina}, \bibinfo{person}{Yakun~Sophia Shao},
  \bibinfo{person}{Yu-Hsin Chen}, \bibinfo{person}{Victor~A. Ying},
  \bibinfo{person}{Anurag Mukkara}, \bibinfo{person}{Rangharajan Venkatesan},
  \bibinfo{person}{Brucek Khailany}, \bibinfo{person}{Stephen~W. Keckler},
  {and} \bibinfo{person}{Joel Emer}.} \bibinfo{year}{2019}\natexlab{}.
\newblock \showarticletitle{Timeloop: A Systematic Approach to {DNN}
  Accelerator Evaluation}. In \bibinfo{booktitle}{\emph{Proceedings of the IEEE
  International Symposium on Performance Analysis of Systems and Software
  (ISPASS)}}. \bibinfo{publisher}{IEEE}, \bibinfo{address}{Piscataway, NJ,
  USA}, \bibinfo{pages}{304--315}.
\newblock
\href{https://doi.org/10.1109/ISPASS.2019.00042}{doi:\nolinkurl{10.1109/ISPASS.2019.00042}}


\bibitem[Park et~al\mbox{.}(2024)]%
        {park2024attacc}
\bibfield{author}{\bibinfo{person}{Jaehyun Park}, \bibinfo{person}{Jaewan
  Choi}, \bibinfo{person}{Kwanhee Kyung}, \bibinfo{person}{Michael~Jaemin Kim},
  \bibinfo{person}{Yongsuk Kwon}, \bibinfo{person}{Nam~Sung Kim}, {and}
  \bibinfo{person}{Jung~Ho Ahn}.} \bibinfo{year}{2024}\natexlab{}.
\newblock \showarticletitle{{AttAcc!}: Unleashing the Power of {PIM} for
  Batched Transformer-Based Generative Model Inference}. In
  \bibinfo{booktitle}{\emph{Proceedings of the 29th ACM International
  Conference on Architectural Support for Programming Languages and Operating
  Systems (ASPLOS)}}. \bibinfo{publisher}{ACM}, \bibinfo{address}{New York, NY,
  USA}, \bibinfo{pages}{103--119}.
\newblock
\href{https://doi.org/10.1145/3620665.3640422}{doi:\nolinkurl{10.1145/3620665.3640422}}


\bibitem[Patel et~al\mbox{.}(2024)]%
        {patel2024splitwise}
\bibfield{author}{\bibinfo{person}{Pratyush Patel}, \bibinfo{person}{Esha
  Choukse}, \bibinfo{person}{Chaojie Zhang}, \bibinfo{person}{Aashaka Shah},
  \bibinfo{person}{{\'I}{\~n}igo Goiri}, \bibinfo{person}{Saeed Maleki}, {and}
  \bibinfo{person}{Ricardo Bianchini}.} \bibinfo{year}{2024}\natexlab{}.
\newblock \showarticletitle{Splitwise: Efficient Generative {LLM} Inference
  Using Phase Splitting}. In \bibinfo{booktitle}{\emph{Proceedings of the 51st
  Annual International Symposium on Computer Architecture (ISCA)}}.
  \bibinfo{publisher}{IEEE}, \bibinfo{address}{Piscataway, NJ, USA},
  \bibinfo{pages}{118--132}.
\newblock
\href{https://doi.org/10.1109/ISCA59077.2024.00019}{doi:\nolinkurl{10.1109/ISCA59077.2024.00019}}


\bibitem[P{\^i}rlea et~al\mbox{.}(2025)]%
        {pirlea2025veil}
\bibfield{author}{\bibinfo{person}{George P{\^i}rlea},
  \bibinfo{person}{Vladimir Gladshtein}, \bibinfo{person}{Elad Kinsbruner},
  \bibinfo{person}{Qiyuan Zhao}, {and} \bibinfo{person}{Ilya Sergey}.}
  \bibinfo{year}{2025}\natexlab{}.
\newblock \showarticletitle{Veil: A Framework for Automated and Interactive
  Verification of Transition Systems}. In \bibinfo{booktitle}{\emph{Proceedings
  of the 37th International Conference on Computer Aided Verification (CAV)}}.
  \bibinfo{publisher}{Springer}, \bibinfo{address}{Cham, Switzerland},
  \bibinfo{pages}{26--41}.
\newblock
\href{https://doi.org/10.1007/978-3-031-98682-6_2}{doi:\nolinkurl{10.1007/978-3-031-98682-6_2}}


\bibitem[Qin et~al\mbox{.}(2025)]%
        {qin2025halfring}
\bibfield{author}{\bibinfo{person}{Le Qin}, \bibinfo{person}{Junwei Cui},
  \bibinfo{person}{Weilin Cai}, \bibinfo{person}{Meng Niu},
  \bibinfo{person}{Yan Yang}, {and} \bibinfo{person}{Jiayi Huang}.}
  \bibinfo{year}{2025}\natexlab{}.
\newblock \showarticletitle{Optimizing All-to-All Collective Communication with
  Fault Tolerance on Torus Networks}. In \bibinfo{booktitle}{\emph{Proceedings
  of the 58th IEEE/ACM International Symposium on Microarchitecture (MICRO)}}.
  \bibinfo{publisher}{ACM}, \bibinfo{address}{New York, NY, USA},
  \bibinfo{pages}{659--674}.
\newblock
\href{https://doi.org/10.1145/3725843.3756057}{doi:\nolinkurl{10.1145/3725843.3756057}}


\bibitem[Qu et~al\mbox{.}(2024)]%
        {qu2024cimmlc}
\bibfield{author}{\bibinfo{person}{Songyun Qu}, \bibinfo{person}{Shixin Zhao},
  \bibinfo{person}{Bing Li}, \bibinfo{person}{Yintao He}, \bibinfo{person}{Xuyi
  Cai}, \bibinfo{person}{Lei Zhang}, {and} \bibinfo{person}{Ying Wang}.}
  \bibinfo{year}{2024}\natexlab{}.
\newblock \showarticletitle{{CIM-MLC}: A Multi-Level Compilation Stack for
  Computing-in-Memory Accelerators}. In \bibinfo{booktitle}{\emph{Proceedings
  of the 29th ACM International Conference on Architectural Support for
  Programming Languages and Operating Systems (ASPLOS)}}.
  \bibinfo{publisher}{ACM}, \bibinfo{address}{New York, NY, USA},
  \bibinfo{pages}{185--200}.
\newblock
\href{https://doi.org/10.1145/3620665.3640359}{doi:\nolinkurl{10.1145/3620665.3640359}}


\bibitem[Reinking et~al\mbox{.}(2021)]%
        {reinking2021perceus}
\bibfield{author}{\bibinfo{person}{Alex Reinking}, \bibinfo{person}{Ningning
  Xie}, \bibinfo{person}{Leonardo de Moura}, {and} \bibinfo{person}{Daan
  Leijen}.} \bibinfo{year}{2021}\natexlab{}.
\newblock \showarticletitle{Perceus: Garbage Free Reference Counting with
  Reuse}. In \bibinfo{booktitle}{\emph{Proceedings of the 42nd ACM SIGPLAN
  International Conference on Programming Language Design and Implementation
  (PLDI)}}. \bibinfo{publisher}{ACM}, \bibinfo{address}{New York, NY, USA},
  \bibinfo{pages}{96--111}.
\newblock
\href{https://doi.org/10.1145/3453483.3454032}{doi:\nolinkurl{10.1145/3453483.3454032}}


\bibitem[Samajdar et~al\mbox{.}(2020)]%
        {samajdar2020scalesim}
\bibfield{author}{\bibinfo{person}{Ananda Samajdar},
  \bibinfo{person}{Jan~Moritz Joseph}, \bibinfo{person}{Yuhao Zhu},
  \bibinfo{person}{Paul Whatmough}, \bibinfo{person}{Matthew Mattina}, {and}
  \bibinfo{person}{Tushar Krishna}.} \bibinfo{year}{2020}\natexlab{}.
\newblock \showarticletitle{A Systematic Methodology for Characterizing
  Scalability of {DNN} Accelerators Using {SCALE-Sim}}. In
  \bibinfo{booktitle}{\emph{Proceedings of the IEEE International Symposium on
  Performance Analysis of Systems and Software (ISPASS)}}.
  \bibinfo{publisher}{IEEE}, \bibinfo{address}{Piscataway, NJ, USA},
  \bibinfo{pages}{58--68}.
\newblock
\href{https://doi.org/10.1109/ISPASS48437.2020.00016}{doi:\nolinkurl{10.1109/ISPASS48437.2020.00016}}


\bibitem[Sun et~al\mbox{.}(2024)]%
        {sun2024anvil}
\bibfield{author}{\bibinfo{person}{Xudong Sun}, \bibinfo{person}{Wenjie Ma},
  \bibinfo{person}{Jiawei~Tyler Gu}, \bibinfo{person}{Zicheng Ma},
  \bibinfo{person}{Tej Chajed}, \bibinfo{person}{Jon Howell},
  \bibinfo{person}{Andrea Lattuada}, \bibinfo{person}{Oded Padon},
  \bibinfo{person}{Lalith Suresh}, \bibinfo{person}{Adriana Szekeres}, {and}
  \bibinfo{person}{Tianyin Xu}.} \bibinfo{year}{2024}\natexlab{}.
\newblock \showarticletitle{Anvil: Verifying Liveness of Cluster Management
  Controllers}. In \bibinfo{booktitle}{\emph{Proceedings of the 18th USENIX
  Symposium on Operating Systems Design and Implementation (OSDI)}}.
  \bibinfo{publisher}{USENIX Association}, \bibinfo{address}{Berkeley, CA,
  USA}, \bibinfo{pages}{649--666}.
\newblock


\bibitem[Tavakkol et~al\mbox{.}(2018)]%
        {tavakkol2018mqsim}
\bibfield{author}{\bibinfo{person}{Arash Tavakkol}, \bibinfo{person}{Juan
  G{\'o}mez-Luna}, \bibinfo{person}{Mohammad Sadrosadati},
  \bibinfo{person}{Saugata Ghose}, {and} \bibinfo{person}{Onur Mutlu}.}
  \bibinfo{year}{2018}\natexlab{}.
\newblock \showarticletitle{{MQSim}: A Framework for Enabling Realistic Studies
  of Modern Multi-Queue {SSD} Devices}. In
  \bibinfo{booktitle}{\emph{Proceedings of the 16th USENIX Conference on File
  and Storage Technologies (FAST)}}. \bibinfo{publisher}{USENIX Association},
  \bibinfo{address}{Berkeley, CA, USA}, \bibinfo{pages}{49--66}.
\newblock


\bibitem[Trippel et~al\mbox{.}(2018)]%
        {trippel2018checkmate}
\bibfield{author}{\bibinfo{person}{Caroline Trippel}, \bibinfo{person}{Daniel
  Lustig}, {and} \bibinfo{person}{Margaret Martonosi}.}
  \bibinfo{year}{2018}\natexlab{}.
\newblock \showarticletitle{{CheckMate}: Automated Synthesis of Hardware
  Exploits and Security Litmus Tests}. In \bibinfo{booktitle}{\emph{Proceedings
  of the 51st Annual IEEE/ACM International Symposium on Microarchitecture
  (MICRO)}}. \bibinfo{publisher}{IEEE}, \bibinfo{address}{Piscataway, NJ, USA},
  \bibinfo{pages}{947--960}.
\newblock
\href{https://doi.org/10.1109/MICRO.2018.00081}{doi:\nolinkurl{10.1109/MICRO.2018.00081}}


\bibitem[Wei et~al\mbox{.}(2025)]%
        {wei2025prosperity}
\bibfield{author}{\bibinfo{person}{Chiyue Wei}, \bibinfo{person}{Cong Guo},
  \bibinfo{person}{Feng Cheng}, \bibinfo{person}{Shiyu Li},
  \bibinfo{person}{Hao~Frank Yang}, \bibinfo{person}{Hai Li}, {and}
  \bibinfo{person}{Yiran Chen}.} \bibinfo{year}{2025}\natexlab{}.
\newblock \showarticletitle{Prosperity: Accelerating Spiking Neural Networks
  via Product Sparsity}. In \bibinfo{booktitle}{\emph{Proceedings of the 31st
  IEEE International Symposium on High-Performance Computer Architecture
  (HPCA)}}. \bibinfo{publisher}{IEEE}, \bibinfo{address}{Piscataway, NJ, USA},
  \bibinfo{pages}{806--820}.
\newblock
\href{https://doi.org/10.1109/HPCA61900.2025.00066}{doi:\nolinkurl{10.1109/HPCA61900.2025.00066}}


\bibitem[Wei et~al\mbox{.}(2026)]%
        {wei2026focus}
\bibfield{author}{\bibinfo{person}{Chiyue Wei}, \bibinfo{person}{Cong Guo},
  \bibinfo{person}{Junyao Zhang}, \bibinfo{person}{Haoxuan Shan},
  \bibinfo{person}{Yifan Xu}, \bibinfo{person}{Ziyue Zhang},
  \bibinfo{person}{Yudong Liu}, \bibinfo{person}{Qinsi Wang},
  \bibinfo{person}{Changchun Zhou}, \bibinfo{person}{Hai Li}, {and}
  \bibinfo{person}{Yiran Chen}.} \bibinfo{year}{2026}\natexlab{}.
\newblock \bibinfo{title}{Focus: A Streaming Concentration Architecture for
  Efficient Vision-Language Models}.
\newblock \bibinfo{howpublished}{Proceedings of the 32nd IEEE International
  Symposium on High-Performance Computer Architecture (HPCA), arXiv preprint
  arXiv:2512.14661}.
\newblock
\urldef\tempurl%
\url{https://arxiv.org/abs/2512.14661}
\showURL{%
\tempurl}


\bibitem[Xie et~al\mbox{.}(2025)]%
        {xie2025unindp}
\bibfield{author}{\bibinfo{person}{Tongxin Xie}, \bibinfo{person}{Zhenhua Zhu},
  \bibinfo{person}{Bing Li}, \bibinfo{person}{Yukai He}, \bibinfo{person}{Cong
  Li}, \bibinfo{person}{Guangyu Sun}, \bibinfo{person}{Huazhong Yang},
  \bibinfo{person}{Yuan Xie}, {and} \bibinfo{person}{Yu Wang}.}
  \bibinfo{year}{2025}\natexlab{}.
\newblock \showarticletitle{{UniNDP}: A Unified Compilation and Simulation Tool
  for Near-{DRAM} Processing Architectures}. In
  \bibinfo{booktitle}{\emph{Proceedings of the 31st IEEE International
  Symposium on High-Performance Computer Architecture (HPCA)}}.
  \bibinfo{publisher}{IEEE}, \bibinfo{address}{Piscataway, NJ, USA},
  \bibinfo{pages}{624--640}.
\newblock
\href{https://doi.org/10.1109/HPCA61900.2025.00054}{doi:\nolinkurl{10.1109/HPCA61900.2025.00054}}


\bibitem[Yang et~al\mbox{.}(2023)]%
        {yang2025cxlmemsim}
\bibfield{author}{\bibinfo{person}{Yiwei Yang}, \bibinfo{person}{Brian Zhao},
  \bibinfo{person}{Yusheng Zheng}, \bibinfo{person}{Pooneh Safayenikoo},
  \bibinfo{person}{Tanvir~Ahmed Khan}, {and} \bibinfo{person}{Andi Quinn}.}
  \bibinfo{year}{2023}\natexlab{}.
\newblock \bibinfo{title}{{CXLMemSim}: A Pure Software Simulated {CXL.mem} for
  Performance Characterization}.
\newblock \bibinfo{howpublished}{arXiv preprint arXiv:2303.06153}.
\newblock
\urldef\tempurl%
\url{https://arxiv.org/abs/2303.06153}
\showURL{%
\tempurl}


\bibitem[Yin et~al\mbox{.}(2025)]%
        {yin2025simphony}
\bibfield{author}{\bibinfo{person}{Ziang Yin}, \bibinfo{person}{Meng Zhang},
  \bibinfo{person}{Nicholas Gangi}, \bibinfo{person}{Rena Huang},
  \bibinfo{person}{Jeff Zhang}, {and} \bibinfo{person}{Jiaqi Gu}.}
  \bibinfo{year}{2025}\natexlab{}.
\newblock \showarticletitle{{SimPhony}: A Device-Circuit-Architecture
  Cross-Layer Modeling and Simulation Framework for Heterogeneous
  Electronic-Photonic {AI} System}. In \bibinfo{booktitle}{\emph{Proceedings of
  the 62nd Annual ACM/IEEE Design Automation Conference (DAC)}}.
  \bibinfo{publisher}{IEEE}, \bibinfo{address}{Piscataway, NJ, USA},
  \bibinfo{pages}{1--7}.
\newblock
\href{https://doi.org/10.1109/DAC63849.2025.11132427}{doi:\nolinkurl{10.1109/DAC63849.2025.11132427}}


\bibitem[Zhang et~al\mbox{.}(2024)]%
        {zhang2024llmcompass}
\bibfield{author}{\bibinfo{person}{Hengrui Zhang}, \bibinfo{person}{August
  Ning}, \bibinfo{person}{Rohan~Baskar Prabhakar}, {and} \bibinfo{person}{David
  Wentzlaff}.} \bibinfo{year}{2024}\natexlab{}.
\newblock \showarticletitle{{LLMCompass}: Enabling Efficient Hardware Design
  for Large Language Model Inference}. In \bibinfo{booktitle}{\emph{Proceedings
  of the 51st Annual International Symposium on Computer Architecture (ISCA)}}.
  \bibinfo{publisher}{IEEE}, \bibinfo{address}{Piscataway, NJ, USA},
  \bibinfo{pages}{1080--1096}.
\newblock
\href{https://doi.org/10.1109/ISCA59077.2024.00082}{doi:\nolinkurl{10.1109/ISCA59077.2024.00082}}


\end{thebibliography}
